\documentclass[aps,prresearch,reprint,superscriptaddress,longbibliography,floatfix]{revtex4-2}

\usepackage{graphicx}
\usepackage{amsmath,amssymb,bm}
\usepackage{dcolumn}
\usepackage{xcolor}
\usepackage[colorlinks=true,linkcolor=blue,citecolor=blue,urlcolor=blue]{hyperref}

\newcommand{\rc}{r_{c}}
\newcommand{\Ex}{E_{0}}
\newcommand{\Eps}{E_{\mathrm{pSDRG}}}
\newcommand{\pt}{p_{2}}
\newcommand{\dmed}{\delta_{50}}
\newcommand{\dnin}{\delta_{90}}
\newcommand{\figref}[1]{Fig.~\ref{#1}}

\begin{document}

\title{Fewer Qubits for Quantum Computation:\\ Partial Strong-Disorder Renormalization before Variational Quantum Eigensolvers on Random Quantum Chains}

\author{Fawaz Hrahsheh}
\email{Contact author: fhrahsheh@hct.ac.ae; fyh44f@umsystem.edu}
\affiliation{Engineering Department, Madinat Zayed Campus, Higher Colleges of Technology, Abu Dhabi, United Arab Emirates}
\affiliation{Department of Physics, Missouri University of Science and Technology, Rolla, Missouri 65409, USA}

\date{\today}

\begin{abstract}
Variational quantum eigensolvers on noisy processors are limited by the number of qubits and by circuit depth. For strongly disordered quantum chains, the strong-disorder renormalization group (SDRG) removes the strongest local terms one at a time by perturbation theory. We stop this procedure at a control ratio $\rc$ and pass the remaining, shorter chain to the variational stage. We test this partial SDRG (pSDRG) on the random transverse-field Ising chain (up to 2048 sites) and the random Ashkin--Teller chain on its four-state Potts line (up to 256 qubits). The 90th percentile of the relative energy error decreases with chain length, while the fraction of qubits removed is nearly independent of it. At the strongest disorder studied, $\rc=8$ removes 40\% of the Ashkin--Teller qubits at a 90th-percentile error of $1.8\times10^{-4}$, where full SDRG errs by $1.4\times10^{-2}$. The leading error of a decimation, derived for both chains, predicts the error of each chain and, added to the energy, lowers the 90th-percentile error by a factor of 4.6 to 17. We also simulate 12-qubit chains at the strongest disorder, with angles optimized without noise and evaluated with depolarizing noise and error mitigation. With a Hamiltonian variational ansatz at equal depth, the reduced chains at $\rc=8$ reach a median error equal to or below that of the full chains with one half to two thirds of the two-qubit gates; at these depths the ansatz is not converged on the full chains. For the Ising chain, with a circuit built from the SDRG clusters, the gain in accuracy is smaller, and pSDRG mainly saves gates.
\end{abstract}

\maketitle

\section{Introduction}
\label{sec:intro}

Disordered quantum magnets show phases and critical points that have no counterpart in clean systems, such as infinite-randomness critical points and quantum Griffiths phases~\cite{Fisher1992,Fisher1995,Vojta2006,Igloi2005,Igloi2018,Vojta2019}. In one dimension many of their ground-state properties can be computed classically, but in higher dimensions, at intermediate disorder, and for dynamics, classical methods become costly. Quantum simulation of many-body systems is a prospective route to such problems~\cite{Fauseweh2024}.

Present quantum processors are noisy, and noise limits both the number of qubits and the circuit depth that give useful answers~\cite{Preskill2018,Cerezo2021,Bharti2022}. In the variational quantum eigensolver (VQE)~\cite{Peruzzo2014,McClean2016,Kandala2017}, a parametrized circuit prepares a trial state and a classical optimizer minimizes its measured energy. Every additional qubit adds gates, parameters, and noise. For critical one-dimensional chains, moreover, the circuit depth needed for a given accuracy grows with the number of qubits, both for a Hamiltonian variational ansatz~\cite{Wiersema2020} and for a generic layered ansatz~\cite{BravoPrieto2020}. A classical step that shrinks the problem handed to the quantum computer without spoiling its accuracy therefore enlarges the range of systems that can be simulated.

Several such steps exist, and each has a cost. Symmetry tapering removes one qubit per conserved $\mathbb{Z}_2$ symmetry and no more~\cite{Bravyi2017}. Entanglement forging~\cite{Eddins2022} and circuit cutting~\cite{Peng2020} split a system into parts at the price of a sampling overhead that grows with the entanglement between the parts. The deep VQE~\cite{Fujii2022} and block renormalization~\cite{Mehrabankar2024} divide the system into fixed blocks, independent of the couplings. None of these schemes adapts to the positions of the strong couplings in a given disorder realization.

Strongly disordered chains offer a reduction that does. Their local energy scales are broadly distributed, so the strongest term can be removed by second-order perturbation theory, which renormalizes its neighbors. Repeating this step is the strong-disorder renormalization group (SDRG)~\cite{Ma1979,Dasgupta1980}. Fisher showed that at the critical point of the random transverse-field Ising chain the distribution of couplings broadens without limit under SDRG, so that the decimation rules become asymptotically exact~\cite{Fisher1992,Fisher1995}. Free-fermion numerics confirmed these predictions~\cite{Young1996,Fisher1998}, and SDRG has become a standard tool for random quantum systems~\cite{Igloi2005,Igloi2018,Refael2004}. Away from the asymptotic limit SDRG is approximate: a decimation whose local gap is not much larger than the neighboring couplings makes a perturbative error, and in a finite chain many early decimations are of this kind~\cite{Fisher1998,Carlon2001}. Classical extensions that keep several states per decimation improve the accuracy by enlarging the classical description~\cite{Hikihara1999,Goldsborough2014}, and a combination of SDRG with contractor renormalization replaces the perturbative decimation by the exact diagonalization of small blocks~\cite{Gittsovich2010}. On the quantum side, the pairing pattern and the effective couplings found by SDRG have been used to design variational circuits for random Heisenberg chains and for the two-dimensional random transverse-field Ising model, including runs on superconducting hardware~\cite{Joch2025,Joch2026,JochFauseweh2026}. Those circuits use the renormalization-group flow to decide where gates are placed, and they keep one qubit per spin.

Here we use SDRG in a different way, as a controlled, sample-adaptive reduction of the number of qubits. We perform only those decimations that are well separated, as measured by a control ratio $r$ between the local gap of a term and its couplings to the rest of the chain, and stop when no term with $r\ge\rc$ is left. The remaining chain has the same form as the original one and is handed to the VQE. We call this procedure partial SDRG (pSDRG). To our knowledge, SDRG has not been used before with a stopping rule that trades the number of qubits against a preset error. The threshold $\rc$ sets that trade-off: the decimated terms are treated to second order, and everything pSDRG leaves is treated without approximation by the variational stage. The new elements are this stopping rule, a per-chain estimate of the leading neglected error of the decimations, which for the Ashkin--Teller chain requires a resummation, and the use of the remaining chain as the input of the VQE.

We test pSDRG on two critical chains for which reference energies are available at large sizes: the random transverse-field Ising chain, which is solvable by free fermions, and the random two-color Ashkin--Teller chain on its $\epsilon=1$ line, the random four-state Potts chain, which is interacting but closed under SDRG~\cite{Senthil1996,Carlon2001}. All results are from classical simulation. Table~\ref{tab:key} lists the main quantitative results; in words, we find the following.
(i) The energy error of a single decimation falls as $r^{-3}$ relative to the decimated coupling. For both chains we derive its leading term. For the Ising chain this term is positive, so that the SDRG energy lies below the exact one; for the Ashkin--Teller chain it consists of three terms of different sign, whose energy denominators have to be resummed. Summed over the decimations of a chain, the leading term predicts the pSDRG error of each individual chain, and adding it to the energy lowers the 90th-percentile error by about one order of magnitude.
(ii) For the Ising chain the relative energy error of pSDRG converges with chain length, and for the Ashkin--Teller chain its 90th percentile decreases up to the largest size studied, while the fraction of qubits removed is nearly independent of length; at fixed target error the number of qubits saved therefore grows in proportion to the chain length. At the strongest disorder studied, pSDRG at $\rc=8$ is about two orders of magnitude more accurate than full SDRG.
(iii) For the Ising chain, site-averaged local observables and disorder-averaged two-point correlations of the reduced chain agree with the exact ones to about $10^{-3}$ at $\rc=8$.
(iv) In 12-qubit simulations with depolarizing noise, symmetry verification, and zero-noise extrapolation, and with a multi-angle Hamiltonian variational ansatz, the reduced chains at the strongest disorder need one half to two thirds of the two-qubit gates of the full chains at equal depth, reach an equal or smaller median error, and have a smaller 90th-percentile error. The smaller 90th percentile is a property of this ansatz and not of the noise. With a circuit designed from the SDRG clusters, which we adapt from Ref.~\cite{JochFauseweh2026}, the full Ising chain is more accurate than with the variational ansatz above. With this circuit the gain from pSDRG reduces to a saving of more than a third of the two-qubit gates at a small gain in accuracy, which grows with the size of the chain. After mitigation, a generic hardware-efficient circuit is less accurate than the variational ansatz in 30 of 32 cases with each circuit at its best depth, and in 81 of 96 cases at an equal number of two-qubit gates. It is more accurate only in the shallowest Ising circuits, and for this circuit, too, pSDRG lowers the error.
(v) With finite-shot optimization of 12-site Ising chains, the reduced chains end at a smaller median error than the full chains at equal shot budget.
The method helps only at strong disorder, and the control ratios show in advance, from the couplings alone, how many qubits it will remove. All test problems here are classically tractable; we use them to certify the error budget, and we make no claim of quantum advantage. Hardware runs are left to future work.

\begin{table*}[t]
\caption{Main quantitative results. $\dnin$ is the 90th percentile of the relative energy error over disorder realizations, and $D=4$ is the strongest disorder studied. In the second part the angles are optimized without noise, all errors are those after symmetry verification and zero-noise extrapolation, and a ratio full/reduced above 1 means that the chain reduced by pSDRG is the more accurate one. A range covers the cases of the cited section, and an arrow gives a value without and with the predicted error added to the energy. SDRG-informed and hardware-efficient refer to the circuits of Secs.~\ref{sec:rga} and \ref{sec:hea}. AT: Ashkin--Teller chain; HVA: Hamiltonian variational ansatz; CNOT: controlled-NOT gate.}
\label{tab:key}
\begin{ruledtabular}
\begin{tabular}{llll}
Result & Value & Conditions & Sec.\\
\hline
\multicolumn{4}{l}{\textit{Classical stage}}\\
Error of one decimation over decimated coupling & $\propto r^{-3}$ & both chains & \ref{sec:onestep}\\
Largest chains with a reference energy & 2048 sites (Ising), 256 qubits (AT) & & \ref{sec:data}\\
Qubits removed & 27\% (Ising), 40\% (AT) & $D=4$, $\rc=8$, largest chains & \ref{sec:sizeerr}\\
$\dnin$ of pSDRG & $8.2\times10^{-5}$ (Ising), $1.8\times10^{-4}$ (AT) & same & \ref{sec:sizeerr}\\
$\dnin$ of full SDRG over $\dnin$ of pSDRG & 320 (Ising), 76 (AT) & same & \ref{sec:sizeerr}\\
Chains predicted within 20\% of the true error & more than 80\% (Ising) & $D=2$ and 4, $\rc\ge4$ & \ref{sec:estimate}\\
Median ratio of predicted to true error & 1.00 to 1.13 (AT) & 256 qubits & \ref{sec:estimate}\\
Factor by which the prediction lowers $\dnin$ & 7 to 17 (Ising), 4.6 to 12 (AT) & $D=2$ and 4, $\rc=4$ to 16 & \ref{sec:estimate}\\
Qubits removable at $\dnin=10^{-4}$ & $27\%\to46\%$ (Ising), $34\%\to53\%$ (AT) & $D=4$ & \ref{sec:estimate}\\
Site and disorder averages of observables & exact to about $10^{-3}$ (Ising) & $\rc=8$ & \ref{sec:observables}\\
\multicolumn{4}{l}{\textit{Variational stage with noise and mitigation}}\\
CNOT gates, reduced/full at equal depth (HVA) & one half to two thirds & 12 qubits, $D=4$, $\rc=8$ & \ref{sec:ladder}\\
Median error, full/reduced (HVA) & 1 (AT, $\pt=10^{-3}$), 2 to 4 (others) & same & \ref{sec:ladder}\\
$\dnin$, full/reduced (HVA) & 2 to 7 & same & \ref{sec:ladder}\\
Median error, HVA/SDRG-informed, full chain & 1.7 to 3.6 & 12 qubits, Ising, $D=2$ and 4 & \ref{sec:rga}\\
$\dnin$, HVA/SDRG-informed, full chain & 2.6 to 14 & same & \ref{sec:rga}\\
Qubits and CNOT gates saved (SDRG-informed) & 29\% and more than a third & 12 qubits, $D=4$, $\rc=8$ & \ref{sec:rga}\\
Median error, full/reduced (SDRG-informed) & 1.15 (12 qubits), 1.7 (14 qubits) & $D=4$, $\pt=10^{-3}$ & \ref{sec:rga}\\
 & 1.3 (14 qubits) & $D=4$, $\pt=3\times10^{-3}$ & \ref{sec:rga}\\
Median error, hardware-efficient/HVA & 1.4 to 14 in 30 of 32, best depths & 12 qubits, $D=2$ and 4 & \ref{sec:hea}\\
Same at equal CNOT count & above 1 in 81 of 96 & same & \ref{sec:hea}\\
Median error, full/reduced (hardware-efficient) & 1.4 to 2.0 (Ising), 3.0 to 6.1 (AT) & 12 qubits, $D=4$, $\rc=8$ & \ref{sec:hea}\\
Median error, full/reduced, finite-shot training & 2 to 2.8 & 12 Ising sites, $D=4$ & \ref{sec:train}\\
\end{tabular}
\end{ruledtabular}
\end{table*}

The paper is organized as follows. Section~\ref{sec:models} introduces the models, the pSDRG procedure, and the error measures. Section~\ref{sec:budget} quantifies the accuracy of the classical stage and the qubits saved and gives an error estimate for individual chains, and Sec.~\ref{sec:observables} the accuracy of observables other than the energy. Section~\ref{sec:vqe} treats the variational stage with noise, error mitigation, and finite shots, and compares three circuits. We discuss scope and limitations in Sec.~\ref{sec:discussion} and conclude in Sec.~\ref{sec:conclusions}. Appendix~\ref{app:psi} contains a consistency check of the Ashkin--Teller decimation rules, Appendix~\ref{app:third} the derivation of the leading error of a decimation, and Appendix~\ref{app:numerics} the numerical details.

\section{Models and method}
\label{sec:models}

\subsection{Random transverse-field Ising chain}

The random transverse-field Ising chain of $L$ sites with open boundaries is
\begin{equation}
H_{\mathrm{I}}=-\sum_{i=1}^{L-1}J_i\,Z_iZ_{i+1}-\sum_{i=1}^{L}h_i\,X_i ,
\label{eq:HI}
\end{equation}
with Pauli operators $X_i$ and $Z_i$ on qubit $i$, positive random couplings $J_i$, and positive random fields $h_i$. We draw
\begin{equation}
J_i=u_i^{D},\qquad h_i=u_i'^{\,D},
\label{eq:dist}
\end{equation}
with $u_i$ and $u_i'$ independent and uniform on $(0,1)$, which is equivalent to the density $P(J)=D^{-1}J^{-1+1/D}$ on $0<J\le1$ and the same density for $h$. Because $J$ and $h$ have the same distribution, the chain is self-dual and critical for every disorder strength $D$; a larger $D$ gives broader distributions of $\ln J$ and $\ln h$. We use $D=1$, 2, and 4. At this critical point SDRG becomes asymptotically exact and the chain flows to an infinite-randomness fixed point~\cite{Fisher1992,Fisher1995,Igloi2005,Igloi2018}. The chain maps onto free fermions~\cite{Jordan1928,Lieb1961,Pfeuty1970}, which gives exact energies and correlation functions for thousands of sites~\cite{Young1996,Fisher1998}. We refer to it as the Ising chain and use it as the controlled example, with no numerical uncertainty in the reference.

The parity $P=\prod_iX_i$ commutes with $H_{\mathrm I}$. In the sector $P=+1$ the chain can be written in bond variables $\tau^z_i=Z_iZ_{i+1}$ ($i=1,\dots,L-1$), with $X_i\to\tau^x_{i-1}\tau^x_i$ in the bulk and $X_1\to\tau^x_1$, $X_L\to\tau^x_{L-1}$ at the ends. This removes one qubit (parity tapering~\cite{Bravyi2017}).

\subsection{Random Ashkin--Teller chain on the $\epsilon=1$ line}

The two-color Ashkin--Teller (AT) chain~\cite{Ashkin1943,Kohmoto1981} consists of two Ising chains, colors $a=1,2$, coupled by four-spin and two-field terms of relative strength $\epsilon$. On the line $\epsilon=1$ the four states of each rung are equivalent and the model is the four-state Potts chain~\cite{Wu1982},
\begin{equation}
H_{\mathrm{AT}}=-\sum_{i=1}^{L-1}J_i\,b_i-\sum_{i=1}^{L}h_i\,g_i ,
\label{eq:HAT}
\end{equation}
\begin{align}
b_i&=Z_{1,i}Z_{1,i+1}+Z_{2,i}Z_{2,i+1}+Z_{1,i}Z_{1,i+1}Z_{2,i}Z_{2,i+1},\\
g_i&=X_{1,i}+X_{2,i}+X_{1,i}X_{2,i},
\end{align}
with $L$ rungs, $2L$ qubits, open boundaries, and couplings again drawn from Eq.~\eqref{eq:dist}, so that this chain is also self-dual and critical for every $D$. Both color parities $P_a=\prod_iX_{a,i}$ are conserved, and tapering both removes two qubits. Unlike the Ising chain, the AT chain is interacting and has no free-fermion solution. Its strong-disorder physics is nevertheless known: the random $q$-state Potts chain flows to the infinite-randomness fixed point of the random transverse-field Ising chain for every $q$~\cite{Senthil1996,Carlon1999}, and the recursion $\tilde\epsilon=\epsilon^2(1+\epsilon)/2$ of the AT coupling ratio leaves $\epsilon=1$ invariant~\cite{Carlon2001,Goswami2008}, so the $\epsilon=1$ line is closed under SDRG. Away from this line the random AT chain has a richer phase diagram~\cite{Carlon2001,Goswami2008,Hrahsheh2012,Hrahsheh2014,Barghathi2015}, which we do not consider here.

\subsection{Decimation rules and energy shifts}

\begin{figure*}[t]
\includegraphics[width=\textwidth]{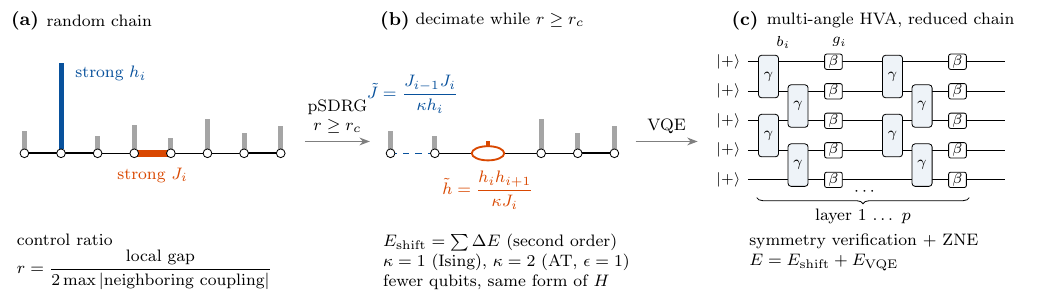}
\caption{Partial SDRG as a front end for the variational quantum eigensolver. (a) A random chain with fields $h_i$ (bars) and couplings $J_i$ (line widths). For every term the control ratio $r$ compares its local gap with its couplings to the rest of the chain. (b) While some term has $r\ge\rc$, the strongest such term is decimated: a strong field removes its site and couples the neighbors by $\tilde J$, a strong bond merges two sites into a cluster with field $\tilde h$, and each step adds a second-order energy shift $\Delta E$; $\kappa=1$ for the Ising chain and $\kappa=2$ for the Ashkin--Teller chain [Eqs.~\eqref{eq:Isite}--\eqref{eq:ATbond}]. The reduced chain has the same form as the original. (c) The reduced chain is handed to a multi-angle Hamiltonian variational ansatz with one angle per bond ($\gamma$) and per site ($\beta$) in each of $p$ layers, followed by symmetry verification and zero-noise extrapolation. The estimate of the ground-state energy is $E_{\mathrm{shift}}+E_{\mathrm{VQE}}$.}
\label{fig:schematic}
\end{figure*}

SDRG removes the strongest local term and treats its neighbors in second-order perturbation theory~\cite{Ma1979,Dasgupta1980,Fisher1992,Igloi2005}, as sketched in \figref{fig:schematic}(b). For the Ising chain, a strong field $h_i$ freezes site $i$ in the $+1$ eigenstate of $X_i$ and couples its neighbors,
\begin{equation}
\tilde J=\frac{J_{i-1}J_i}{h_i},\qquad \Delta E=-h_i-\frac{J_{i-1}^2+J_i^2}{2h_i},
\label{eq:Isite}
\end{equation}
and a strong bond $J_i$ merges sites $i$ and $i+1$ into a cluster with
\begin{equation}
\tilde h=\frac{h_ih_{i+1}}{J_i},\qquad \Delta E=-J_i-\frac{h_i^2+h_{i+1}^2}{2J_i}.
\label{eq:Ibond}
\end{equation}
For the $\epsilon=1$ AT chain the rung term $-h_ig_i$ has a nondegenerate ground state of energy $-3h_i$ and a threefold excited level at $+h_i$, and the bond term $-J_ib_i$ has the same spectrum with fourfold larger degeneracies. The rules then carry an additional factor of 2 in the denominators~\cite{Senthil1996,Carlon2001},
\begin{align}
\text{site:}\ &\tilde J=\frac{J_{i-1}J_i}{2h_i},\ \ \Delta E=-3h_i-\frac{3(J_{i-1}^2+J_i^2)}{4h_i},\label{eq:ATsite}\\
\text{bond:}\ &\tilde h=\frac{h_ih_{i+1}}{2J_i},\ \ \Delta E=-3J_i-\frac{3(h_i^2+h_{i+1}^2)}{4J_i}.\label{eq:ATbond}
\end{align}
At a chain end the missing neighbor is dropped: a site decimation at the end generates no new coupling. The parities survive every decimation, so the reduced chain can be tapered in the same way as the original one. Appendix~\ref{app:psi} shows that Eqs.~\eqref{eq:ATsite} and \eqref{eq:ATbond} reproduce the known tunneling exponent $\psi=1/2$.

\subsection{Control ratio and stopping rule}

We measure how well separated a term is by the control ratio
\begin{equation}
r=\frac{\Delta_0}{2\max_j|V_j|},
\label{eq:r}
\end{equation}
the local gap $\Delta_0$ of the term divided by twice the largest coupling $V_j$ that connects it to the rest of the chain. For the Ising chain $\Delta_0=2h_i$ or $2J_i$, so $r=h_i/\max(J_{i-1},J_i)$ for a site and $r=J_i/\max(h_i,h_{i+1})$ for a bond. For the AT chain $\Delta_0=4h_i$ or $4J_i$, so $r=2h_i/\max(J_{i-1},J_i)$ and $r=2J_i/\max(h_i,h_{i+1})$. A given value of $\rc$ therefore corresponds to coupling ratios twice as small in the AT chain as in the Ising chain.

With threshold $\rc$, pSDRG repeats one step: among all terms with $r\ge\rc$ it decimates the one with the largest coupling, updates the chain with Eqs.~\eqref{eq:Isite}--\eqref{eq:ATbond}, and stops when no term with $r\ge\rc$ is left. The output is an energy shift $E_{\mathrm{shift}}=\sum\Delta E$ and a shorter chain of the same form with ground-state energy $E_{\mathrm{red}}$. The pSDRG energy is
\begin{equation}
\Eps=E_{\mathrm{shift}}+E_{\mathrm{red}} .
\label{eq:Eps}
\end{equation}
In the hybrid scheme $E_{\mathrm{red}}$ is replaced by the variational estimate $E_{\mathrm{VQE}}$ of the reduced chain (\figref{fig:schematic}). Full SDRG is the limit $\rc\to0$, in which every term is decimated and no chain is left; we use it as the classical baseline.

The procedure neglects terms of third and higher order in the ratio of the neighboring couplings to the local gap, and only for the terms it decimates. The control ratio compares a term only with the couplings attached to it; the energy scales of the neighboring terms enter the error at third order and are treated in Sec.~\ref{sec:budget}. The terms it leaves, those with $r<\rc$, are the ones for which perturbation theory is unreliable, and they are kept without approximation for the variational stage. A large $\rc$ keeps only very well-separated decimations, which are accurate, and removes few qubits; a small $\rc$ removes many qubits at a larger error. Because $r$ is computed from the couplings of the realization, the number of qubits that will be removed is known before any quantum computation: at weak disorder few terms reach $r\ge\rc$ and pSDRG removes almost nothing.

\subsection{Error measures}

All errors in this paper are relative errors of an energy estimate $E$ with respect to the ground-state energy $\Ex$ of the full chain,
\begin{equation}
\delta=\frac{|E-\Ex|}{|\Ex|} .
\label{eq:delta}
\end{equation}
For the classical stage, $E=\Eps$ with $E_{\mathrm{red}}$ computed exactly or by the density-matrix renormalization group (DMRG)~\cite{White1992,Schollwock2011}. For the variational stage, $E=E_{\mathrm{shift}}+E_{\mathrm{VQE}}$, so that $\delta$ is the total error with respect to the full chain and includes the pSDRG error. The distribution of $\delta$ over disorder realizations is broad, so we quote its median $\dmed$ and its 90th percentile $\dnin$. No disorder realization was selected or discarded. Uncertainties are 95\% bootstrap intervals over the chains (Appendix~\ref{app:numerics}).

\section{Accuracy of the classical stage}
\label{sec:budget}

\subsection{Error of a single decimation}
\label{sec:onestep}

\begin{figure*}[t]
\includegraphics[width=0.95\textwidth]{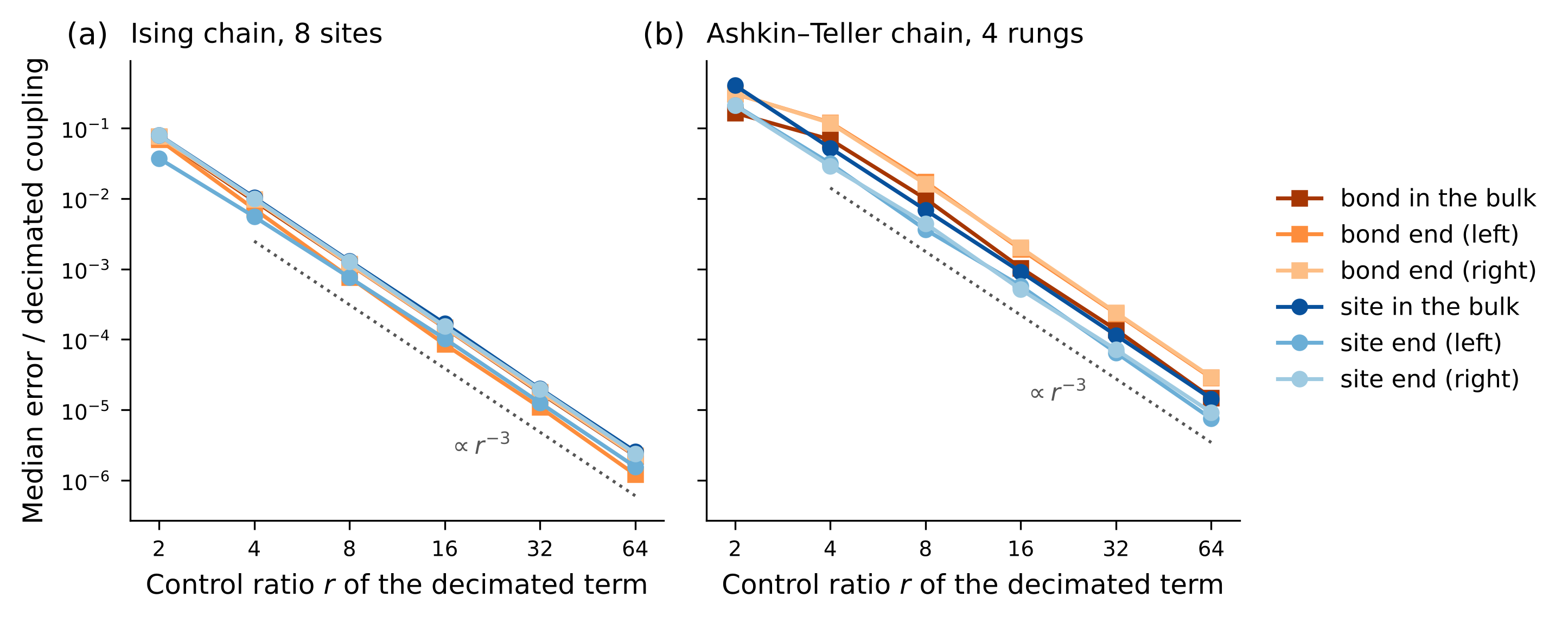}
\caption{Error of a single SDRG decimation versus the control ratio $r$ of the decimated term, from exact diagonalization of 8-qubit chains: (a) Ising chain of eight sites, (b) $\epsilon=1$ Ashkin--Teller chain of four rungs. All couplings and fields are uniform on $(0.5,1)$ except the decimated term, which is set to give the control ratio $r$. Shown is the median over 200 chains of $|E_{\mathrm{SDRG}}-\Ex|$ divided by the decimated coupling, for site and bond decimations in the bulk and at the two chain ends. Dotted lines: slope $-3$.}
\label{fig:onestep}
\end{figure*}

We first measured the energy error of single decimations by exact diagonalization of 8-qubit chains, with eight Ising sites or four AT rungs. All couplings and fields were drawn uniformly from $(0.5,1)$. One term, a site or a bond in the bulk or at a chain end, was then set so that its control ratio is exactly $r$, and it was decimated once; we used 200 chains for each case and each $r$. Figure~\ref{fig:onestep} shows the median error divided by the decimated coupling. It falls as a power of $r$ in all six cases, with log-log slopes for $r=4$ to $64$ between $-2.95$ and $-3.12$ for the Ising chain and between $-2.91$ and $-3.05$ for the AT chain.

The $r^{-3}$ law and the sign of the error can be derived for the Ising chain. Consider the decimation of site $i$ and write the coupling of this site to the rest of the chain as $V=-Z_iA$ with $A=J_{i-1}Z_{i-1}+J_iZ_{i+1}$. The rules of Eq.~\eqref{eq:Isite} follow from second-order perturbation theory in $V$ with the energy denominator $2h_i$. This denominator ignores that the operator $A$ also changes the energy of the rest of the chain, because $Z_{i\pm1}$ does not commute with the fields $h_{i\pm1}X_{i\pm1}$. Expanding the full denominator to first order in the Hamiltonian $H_{\mathrm{rest}}$ of the rest of the chain gives the leading correction (Appendix~\ref{app:third})
\begin{align}
\Ex-E_{\mathrm{SDRG}}&\simeq\frac{\langle[A,[H_{\mathrm{rest}},A]]\rangle}{8h_i^2}\nonumber\\
&=\frac{J_{i-1}^2h_{i-1}\langle X_{i-1}\rangle+J_i^2h_{i+1}\langle X_{i+1}\rangle}{2h_i^2},
\label{eq:third}
\end{align}
and the corresponding expression for the decimation of bond $i$ is $[h_i^2J_{i-1}\langle Z_{i-1}Z_i\rangle+h_{i+1}^2J_{i+1}\langle Z_{i+1}Z_{i+2}\rangle]/(2J_i^2)$. For two sites the exact energy is $-[(h_1+h_2)^2+J^2]^{1/2}$, and the error of the decimation of site 1 is $J^2h_2/[2h_1(h_1+h_2)]$ to leading order in $J$, which agrees with Eq.~\eqref{eq:third} for $h_2\ll h_1$. In an eight-site test with the exact expectation values of the chain that remains after the decimation, the ratio of the measured error to Eq.~\eqref{eq:third} is between 0.98 and 1.03 for all bulk site and bond decimations at $r=64$ (100 chains each) and between 0.83 and 1.43 at $r=4$, with medians of 1.00 and 1.00 to 1.05.

Equation~\eqref{eq:third} has three consequences. First, the neglected term is of third order in the small energies, two powers of the couplings to the decimated term and one power of a neighboring field or coupling, divided by the square of the local gap. When the neighboring fields and couplings are comparable to each other and are held fixed, the error falls as $r^{-2}$, and as $r^{-3}$ relative to the decimated coupling, which is the quantity shown in \figref{fig:onestep}. Second, for the positive couplings and fields considered here the correction is positive, because $\langle X_j\rangle$ and $\langle Z_jZ_{j+1}\rangle$ are positive in the ground state: SDRG gives an energy that is too low. Indeed, the SDRG energy lies below the exact energy in every one of the 7200 single decimations of the Ising test. Third, the control ratio bounds only the couplings attached to the decimated term. If a neighboring field $h_{i\pm1}$ is itself comparable to $h_i$, the expansion behind Eq.~\eqref{eq:third} is no longer justified, and the error is of relative order $r^{-2}$, not $r^{-3}$. A large control ratio alone therefore does not guarantee an accurate decimation; the ratio $e_n/h_i$ of the excitation energy of a neighbor to the decimated field is a second measure of its quality. This case is covered by keeping the mean excitation energy of each neighbor in the denominator. With $e_n=h_n\langle X_n\rangle$ for the neighbors $n=i\pm1$ and $J_n$ the coupling to neighbor $n$,
\begin{equation}
\Ex-E_{\mathrm{SDRG}}\simeq\sum_{n=i\pm1}\frac{J_n^2\,e_n}{2h_i\,(h_i+e_n)} .
\label{eq:resum}
\end{equation}
Equation~\eqref{eq:resum} reduces to Eq.~\eqref{eq:third} for $e_n\ll h_i$ and reproduces the two-site result above. For a single neighbor it is an upper bound on the part of the error that is of second order in $J_n$, by Jensen's inequality applied to the energy denominator.

In the AT chain the decimated rung has a threefold excited level, and the bond terms also connect these three states with each other. Sequences of three bond terms that take the rung through two different excited states then contribute at third order, which has no counterpart in the Ising chain. For the decimation of rung $i$ we find (Appendix~\ref{app:third})
\begin{align}
\Ex-E_{\mathrm{SDRG}}\simeq{}&\sum_{n=i\pm1}\frac{J_n^2h_n\langle g_n\rangle}{4h_i^2}-\frac{3\,(J_{i-1}^3+J_i^3)}{8h_i^2}\nonumber\\
&-\frac{3J_{i-1}J_i\,(J_{i-1}+J_i)}{8h_i^2}\,\langle\tilde b\rangle ,
\label{eq:thirdAT}
\end{align}
where $J_n$ is the coupling between rungs $i$ and $n$, and $\tilde b$ is the bond operator of the generated coupling between rungs $i-1$ and $i+1$. At a chain end the terms of the missing neighbor and the last term are absent. The first term is the denominator correction of Eq.~\eqref{eq:third}: a bond term changes two of the three terms of $g_n$. The second term is a constant, and the third is a correction to the generated coupling, $\tilde J=J_{i-1}J_i/(2h_i)\,[1+3(J_{i-1}+J_i)/(4h_i)]$. The expression for the decimation of bond $i$ follows from the duality of the chain, with fields and couplings and the operators $g$ and $b$ exchanged. We checked Eq.~\eqref{eq:thirdAT} and its dual by exact diagonalization of chains of five rungs, with exact expectation values (60 chains for each case and $r$): the median ratio of the measured error to the formula is 0.99 to 1.00 at $r=64$ for site and bond decimations in the bulk and at a chain end, 0.92 to 1.03 at $r=8$, and 0.69 to 1.09 at $r=4$.

All three terms are of third order, so the error relative to the decimated coupling again falls as $r^{-3}$. Their signs differ: the first term is positive, the second is negative, and the third is negative when the generated term has a positive expectation value. The sign of the total therefore depends on the chain. In the test of \figref{fig:onestep} the SDRG energy lies below the exact energy in 95\% to 100\% of the site decimations and above it in 89\% to 100\% of the bond decimations. Equation~\eqref{eq:thirdAT} accounts for this difference: in these short open chains the field generated by a bond decimation has a much larger expectation value than the coupling generated by a site decimation, so that the negative third term is large for bonds and small for sites. In neither model is the SDRG energy an upper bound to $\Ex$, and for the AT chain the error has no fixed sign. The tests of this subsection concern one decimation and use exact expectation values. The following subsections treat the accumulated error of a complete pSDRG run, first as percentiles over disorder realizations and then, in Sec.~\ref{sec:estimate}, as a prediction for each chain that needs no input beyond the couplings.

\subsection{References and data sets}
\label{sec:data}

\begin{table*}[t]
\caption{Data sets. All chains have open boundaries and couplings drawn from Eq.~\eqref{eq:dist}, except in the single-decimation test, where couplings and fields are uniform on $(0.5,1)$. Chains per point: number of disorder realizations for each size and each $D$. Targets: values of $\rc$, or the full chain. AT: Ashkin--Teller chain; one AT rung is two qubits. The error-estimate test of the AT chain uses the chains of the AT error budget.}
\label{tab:data}
\begin{ruledtabular}
\begin{tabular}{lllllll}
Study & Model & Size & $D$ & Chains per point & Targets & Sec.\\
\hline
Single decimation & Ising, AT & 8 qubits & & 200 & $r=2$ to 64 & \ref{sec:onestep}\\
Error budget & Ising & 32, 64, \dots, 2048 sites & 1, 2, 4 & 2000 & $\rc=2$, 4, 8, 16, 32 & \ref{sec:sizeerr} to \ref{sec:saved}\\
Error budget & AT & 8, 16, 32, 64, 128 rungs & 1, 2, 4 & 200 & $\rc=4$, 8, 16, 32 & \ref{sec:sizeerr} to \ref{sec:estimate}\\
Error estimate & Ising & 32 to 512 sites & 1, 2, 4 & 1000 to 200\footnotemark[1] & $\rc=2$ to 32 & \ref{sec:estimate}\\
Observables & Ising & 32 to 1024 sites & 1, 2, 4 & 1000\footnotemark[2] & $\rc=4$ to 32 & \ref{sec:observables}\\
Noise study & Ising, AT & 12 qubits & 2, 4 & 200 & full, $\rc=8$, $\rc=4$ & \ref{sec:ladder} to \ref{sec:hea}\\
Size study & Ising, AT & 8, 10, 12, 14 qubits & 4 & 100\footnotemark[3] & full, $\rc=8$, $\rc=4$ & \ref{sec:size}, \ref{sec:rga}\\
Finite-shot training & Ising & 12 sites & 4 & 20 & full, $\rc=8$ & \ref{sec:train}\\
Tunneling exponent & Ising, AT & 64 to 16\,384 sites or rungs & 2, 4 & 2000 & full SDRG & App.~\ref{app:psi}\\
\end{tabular}
\end{ruledtabular}
\footnotetext[1]{1000 chains for 32 and 64 sites, 500 for 128 and 256, and 200 for 512.}
\footnotetext[2]{200 chains at 1024 sites.}
\footnotetext[3]{50 chains at 14 qubits.}
\end{table*}

For the Ising chain the exact ground-state energy is $\Ex=-\sum_ks_k$, where $s_k$ are the singular values of the $L\times L$ bidiagonal matrix with diagonal $h_i$ and subdiagonal $J_i$~\cite{Lieb1961,Young1996}. For the AT chain we used exact diagonalization in the tapered sector for chains of up to 10 rungs and two-site DMRG with TeNPy~\cite{Hauschild2018} for longer chains, with bond dimension $\chi=128$ at $D=1$ and $\chi=64$ at $D=2$ and 4. Table~\ref{tab:data} lists the data sets of this and the following sections; the AT error budget covers 16 to 256 qubits. One AT chain in ten at 16 rungs and above (240 chains) was repeated at $\chi=192$ or $128$; the energies changed by at most $8.1\times10^{-7}$ in relative terms, which sets the resolution of the AT errors. In this section $E_{\mathrm{red}}$ is computed with the same reference method as $\Ex$, so $\delta$ is the error of the classical stage alone.

\subsection{Sign and size dependence of the total error}
\label{sec:sizeerr}

\begin{figure*}[t]
\includegraphics[width=\textwidth]{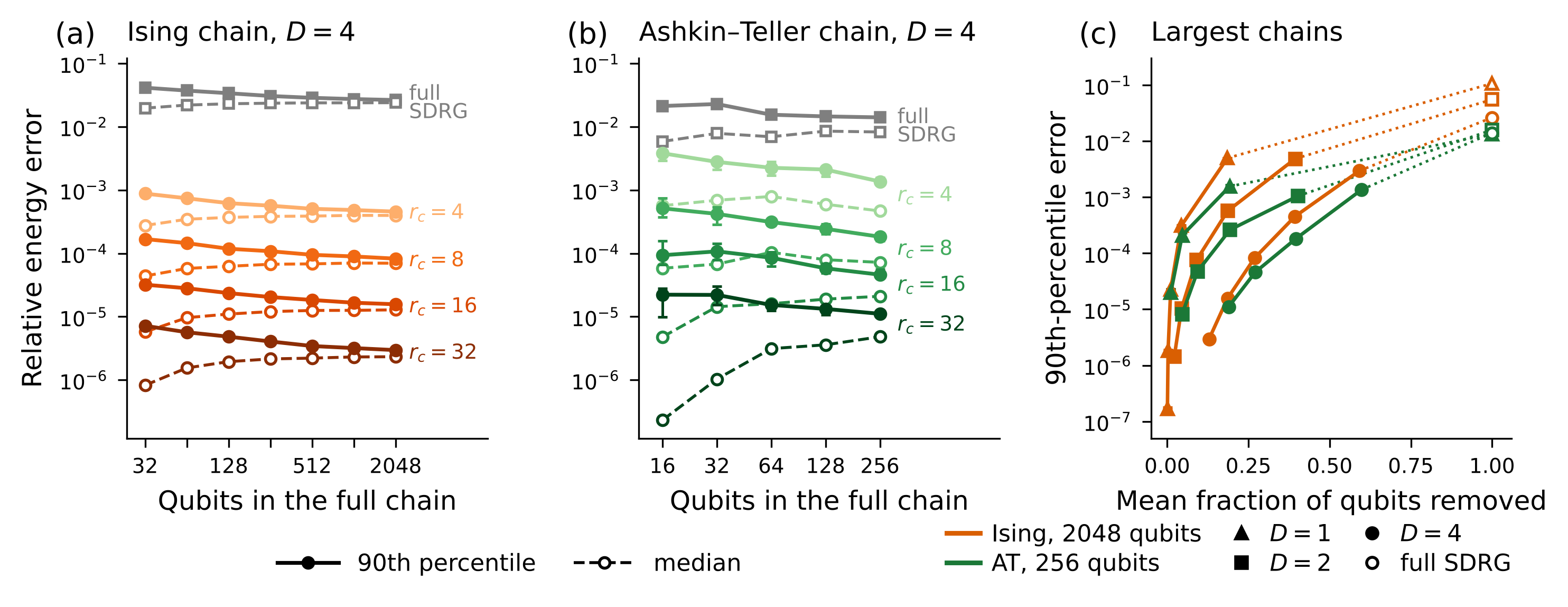}
\caption{Relative energy error of pSDRG with an exact solution of the reduced chain. (a) Ising chain, $D=4$, 2000 chains per point: median (open symbols, dashed lines) and 90th percentile (filled symbols, solid lines) versus the number of qubits of the full chain for $\rc=4$, 8, 16, and 32; gray squares: full SDRG on the same chains. (b) The same for the $\epsilon=1$ Ashkin--Teller (AT) chain, 200 chains per point ($2L$ qubits for $L$ rungs). (c) 90th percentile versus the mean fraction of qubits removed for the largest chains and $D=1$, 2, and 4; along each curve $\rc$ decreases from left to right ($\rc=32$ to 2 for the Ising chain, 32 to 4 for the AT chain); open symbols at fraction 1 are full SDRG. In (c), AT points below $2\times10^{-6}$, close to the resolution of the DMRG reference ($8.1\times10^{-7}$, Sec.~\ref{sec:sizeerr}), are not shown. Bars on the pSDRG 90th percentiles are 95\% bootstrap intervals; for the Ising chain they are smaller than the symbols.}
\label{fig:budget}
\end{figure*}

\begin{table}[t]
\caption{Size dependence of the pSDRG error at $D=4$ and $\rc=8$ (data of \figref{fig:budget}). Median $\dmed$, 90th percentile $\dnin$, and largest value $\delta_{\max}$ of the relative energy error over the chains, in units of $10^{-4}$, and mean fraction of qubits removed. Last column: $\dnin$ after the correction of Sec.~\ref{sec:estimate}, over the chains with at least one decimation (193 of 200 at 8 rungs, all chains otherwise). For the AT chain the 95\% bootstrap intervals of the two 90th percentiles are given as deviations; for the Ising chain the interval of $\dnin$ lies within 7\% of the value at 32 sites and within 3\% from 128 sites on.}
\label{tab:sizeclass}
\begin{ruledtabular}
\begin{tabular}{rccccc}
Size & $\dmed$ & $\dnin$ & $\delta_{\max}$ & Removed & $\dnin$ corr.\\
\hline
\multicolumn{6}{l}{Ising chain (sites), 2000 chains per size}\\
32 & 0.44 & 1.7 & 4.7 & 0.275 & \\
64 & 0.58 & 1.4 & 3.3 & 0.275 & \\
128 & 0.62 & 1.2 & 2.4 & 0.270 & \\
256 & 0.67 & 1.1 & 2.1 & 0.271 & \\
512 & 0.68 & 0.95 & 1.5 & 0.269 & \\
1024 & 0.70 & 0.89 & 1.3 & 0.269 & \\
2048 & 0.70 & 0.82 & 1.0 & 0.269 & \\
\multicolumn{6}{l}{AT chain (rungs), 200 chains per size}\\
8 & 0.58 & $5.1^{+2.4}_{-1.4}$ & 21 & 0.453 & $0.26^{+0.19}_{-0.07}$\\
16 & 0.68 & $4.2^{+1.2}_{-1.3}$ & 19 & 0.413 & $0.36^{+0.09}_{-0.10}$\\
32 & 1.0 & $3.1^{+0.4}_{-0.4}$ & 13 & 0.406 & $0.34^{+0.09}_{-0.09}$\\
64 & 0.79 & $2.4^{+0.5}_{-0.4}$ & 4.3 & 0.394 & $0.31^{+0.09}_{-0.05}$\\
128 & 0.72 & $1.8^{+0.3}_{-0.3}$ & 3.8 & 0.396 & $0.23^{+0.08}_{-0.04}$\\
\end{tabular}
\end{ruledtabular}
\end{table}

\textit{Sign.} The total pSDRG error inherits the sign structure of the single decimations. For the Ising chain $\Eps<\Ex$ in each of the 187\,438 combinations of chain and $\rc$ in which at least one term is decimated. For the AT chain the sign depends on $\rc$: at 128 rungs and $D=4$, $\Eps$ lies above $\Ex$ in 81.5\% of the chains at $\rc=4$ and below it in 77\%, 94.5\%, and 97.5\% of the chains at $\rc=8$, 16, and 32. The errors of the individual decimations thus do not cancel on average. Their sum grows in proportion to the number of decimations, which is proportional to $L$, and so does $|\Ex|$. The relative error $\delta$ is the ratio of two extensive quantities and should converge to a constant at large $L$, with a distribution that narrows.

\textit{Ising chain.} Figure~\ref{fig:budget}(a) and Table~\ref{tab:sizeclass} show this behavior. At $D=4$ and $\rc=8$ the median rises slowly with $L$ and the 90th percentile falls by a factor of 2 between $L=32$ and 2048; between $L=1024$ and 2048 the median changes by less than 1\%. The converged error falls by a factor of 5 to 8 for each doubling of $\rc$. Part of this decrease comes from the smaller number of decimations. Divided by the change in the fraction of sites removed, the median and the 90th percentile at $L=2048$ fall by a factor of 3.6 to 3.9 per doubling for $D=2$ and 4 and $\rc\ge4$, close to the factor of 4 that the $r^{-2}$ dependence of the absolute error of a single decimation at fixed neighboring scales gives (Sec.~\ref{sec:onestep}). The mean fraction of sites removed does not depend on $L$. Full SDRG on the same chains has $\dnin=2.6\times10^{-2}$ at $L=2048$, 320 times the value at $\rc=8$.

\textit{AT chain.} For the interacting chain [\figref{fig:budget}(b)] the sizes are smaller and the convergence is not complete. At $D=4$ the 90th percentile decreases by a factor of 2 to 3 between 8 and 128 rungs for every $\rc$, and at $\rc=8$ the largest error among the 200 chains falls by a factor of 5 (Table~\ref{tab:sizeclass}). Each of these 90th percentiles rests on about 20 chains, so we check the decrease with 95\% bootstrap intervals [bars in \figref{fig:budget}(b)]. The chains of different sizes are independent and are resampled independently. The ratio of the 90th percentiles at 8 and at 128 rungs has an interval above 1 for $\rc=4$, 8, and 16 (2.0 to 4.3 at $\rc=8$), but not for $\rc=32$ (0.91 to 2.5); the ratio between 32 and 128 rungs has an interval above 1 for every $\rc$ (1.07 to 1.60 at $\rc=32$). Between 64 and 128 rungs the decrease is resolved only for $\rc=4$ and 8.

The median at $\rc=8$ shows no trend, but the medians at $\rc=16$ and 32 are still rising at 128 rungs. We therefore state for the AT chain that the upper part of the error distribution does not grow up to 256 qubits; the converged values are not yet known. The fraction of qubits removed at $\rc=8$ is nearly constant from 16 to 128 rungs (41.3\% and 39.6\%, with intervals of 39.4\% to 43.3\% and 38.8\% to 40.5\%). Full SDRG has $\dnin=1.4\times10^{-2}$ at 128 rungs, 76 times the value at $\rc=8$, and its energy lies above $\Ex$ in all 200 chains.

\begin{table*}[t]
\caption{90th-percentile relative energy error $\dnin$ of pSDRG, with the mean fraction of qubits removed in brackets, for the largest chains. AT: 128 rungs (256 qubits), 200 chains; Ising: 2048 sites, 2000 chains. Last column: full SDRG on the same chains. The AT entry at $D=1$ and $\rc=32$ is below the resolution of the DMRG reference. The 95\% bootstrap intervals of the pSDRG entries lie within $-16\%$ and $+22\%$ of the entry for the AT chain and within 5\% for the Ising chain (2.3\% for $D\ge2$).}
\label{tab:budget}
\begin{ruledtabular}
\begin{tabular}{lccccc}
 & $\rc=4$ & $\rc=8$ & $\rc=16$ & $\rc=32$ & full SDRG \\
\hline
AT, $D=4$ & $1.4\times10^{-3}$ [60\%] & $1.8\times10^{-4}$ [40\%] & $4.6\times10^{-5}$ [27\%] & $1.1\times10^{-5}$ [19\%] & $1.4\times10^{-2}$\\
AT, $D=2$ & $1.0\times10^{-3}$ [40\%] & $2.6\times10^{-4}$ [19\%] & $4.8\times10^{-5}$ [9\%] & $8\times10^{-6}$ [5\%] & $1.6\times10^{-2}$\\
AT, $D=1$ & $1.6\times10^{-3}$ [19\%] & $2.1\times10^{-4}$ [5\%] & $2.0\times10^{-5}$ [1\%] & n/a [0.3\%] & $1.3\times10^{-2}$\\
Ising, $D=4$ & $4.6\times10^{-4}$ [39\%] & $8.2\times10^{-5}$ [27\%] & $1.6\times10^{-5}$ [19\%] & $3.0\times10^{-6}$ [13\%] & $2.6\times10^{-2}$\\
Ising, $D=2$ & $5.7\times10^{-4}$ [19\%] & $7.6\times10^{-5}$ [9\%] & $1.0\times10^{-5}$ [4\%] & $1.4\times10^{-6}$ [2\%] & $5.5\times10^{-2}$\\
Ising, $D=1$ & $3.1\times10^{-4}$ [4\%] & $2.3\times10^{-5}$ [1\%] & $1.8\times10^{-6}$ [0.3\%] & $1.7\times10^{-7}$ [0.07\%] & $1.1\times10^{-1}$\\
\end{tabular}
\end{ruledtabular}
\end{table*}

\textit{Error relative to the remaining chain.} Equation~\eqref{eq:delta} divides by the total energy, which at strong disorder is dominated by the strong terms that pSDRG removes. Divided instead by $|E_{\mathrm{red}}|$, the energy of the chain that the variational stage has to solve, the 90th-percentile error at $\rc=8$ and $D=4$ is $1.4\times10^{-4}$ instead of $9.5\times10^{-5}$ for 200 Ising chains of 512 sites, and $3.6\times10^{-4}$ instead of $1.8\times10^{-4}$ for the AT chains of 128 rungs; the median of $|\Ex|/|E_{\mathrm{red}}|$ is 1.5 and 1.9. At $D=2$ this ratio is 1.1 (Ising) and 1.3 (AT). The error relative to the remaining problem is therefore up to about twice the error of Eq.~\eqref{eq:delta} and stays of order $10^{-4}$ at $\rc=8$.

\subsection{Disorder strength}

Table~\ref{tab:budget} and \figref{fig:budget}(c) collect the error budget at the largest sizes. For $\rc\le8$ the error at fixed $\rc$ varies by less than a factor of 4 between $D=1$ and $D=4$. What depends strongly on $D$ is the fraction of qubits removed, which at $\rc=8$ falls from 40\% of the AT qubits at $D=4$ to 5\% at $D=1$. At $D=1$ pSDRG removes almost nothing once $\rc\ge8$. This is the expected scope of the method. It is useful where the local energy scales are broadly distributed, and the control ratios show before any quantum computation whether this is the case for a given realization. The AT chain at $\rc$ removes nearly the same fraction as the Ising chain at $\rc/2$, as expected from the factor of 2 in the AT control ratio.

\subsection{Qubits saved at a target error}
\label{sec:saved}

\begin{figure*}[t]
\includegraphics[width=0.85\textwidth]{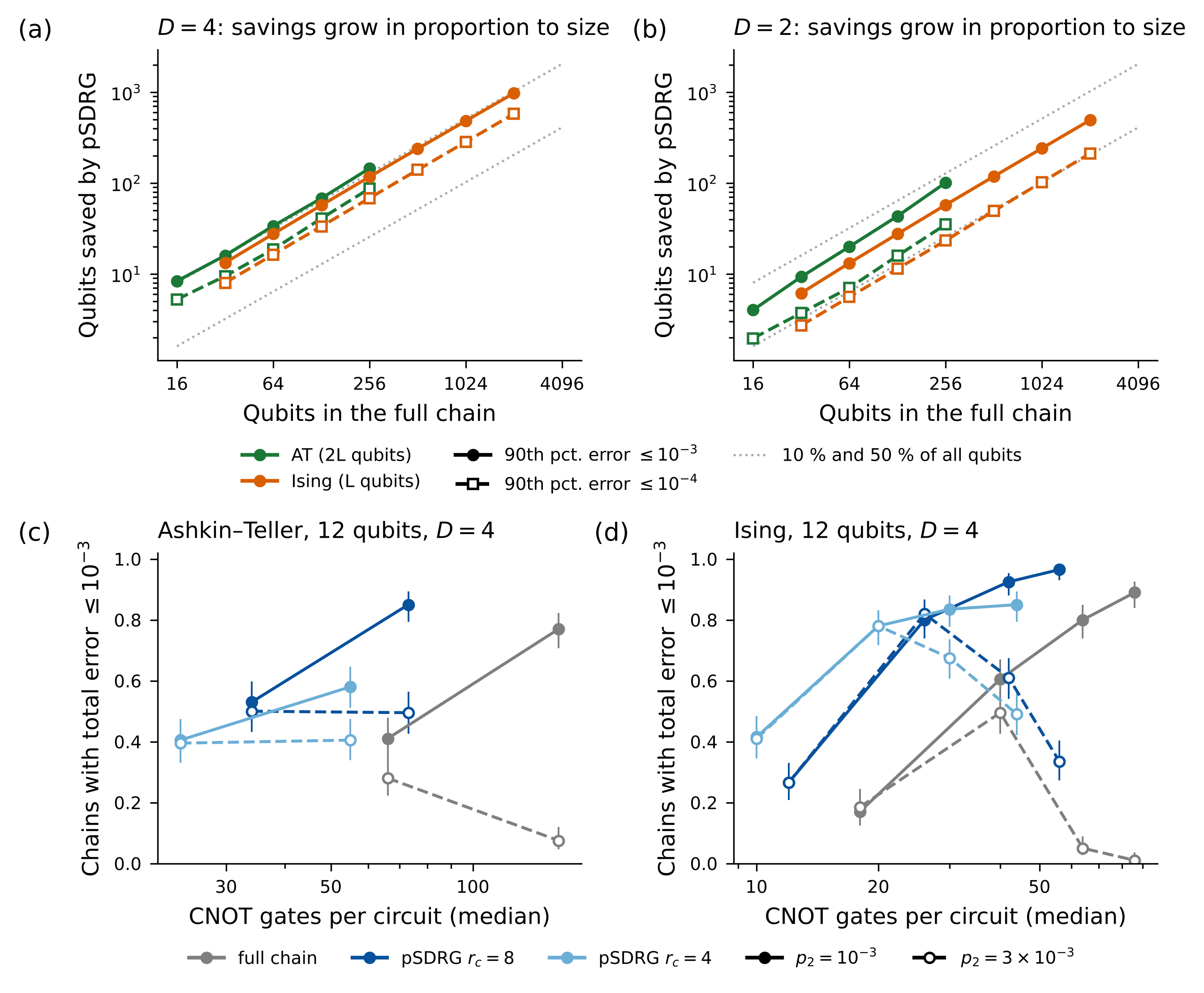}
\caption{Resources needed to reach a target error. (a,b) Qubits saved by pSDRG at a target 90th-percentile energy error of $10^{-3}$ (filled circles, solid lines) and $10^{-4}$ (open squares, dashed lines) versus the number of qubits of the full chain, for $D=4$ and $D=2$; dotted lines mark 10\% and 50\% of all qubits. The classical stage alone is evaluated (exact reduced-chain energy). (c,d) Share of 12-qubit chains whose total energy error after symmetry verification and linear zero-noise extrapolation is at most $10^{-3}$, versus the median number of controlled-NOT (CNOT) gates after transpilation; each point is one circuit depth $p$; filled symbols and solid lines: noise strength $\pt=10^{-3}$; open symbols and dashed lines: $\pt=3\times10^{-3}$ (see Sec.~\ref{sec:vqe}); 200 chains, $D=4$; bars are 95\% Wilson intervals.}
\label{fig:resources}
\end{figure*}

\begin{table}[t]
\caption{Mean fraction of qubits that pSDRG removes at a target 90th-percentile error $\dnin$, obtained by interpolation in $\rc$. An arrow gives the fraction without and with the correction of Sec.~\ref{sec:estimate}; in brackets, the number of qubits saved without the correction. The Ising rows at 512 sites use the 200 chains of the error-estimate test. The entry n/a marks a case that the range of $\rc$ does not reach. With the interpolation repeated in each bootstrap resample, the 95\% intervals of the fractions lie within 2.4 percentage points of the entries for the AT chain and within 1.2 points for the Ising chain.}
\label{tab:saved}
\begin{ruledtabular}
\begin{tabular}{llccc}
 & & \multicolumn{3}{c}{Target $\dnin$}\\
Chain, qubits & $D$ & $10^{-3}$ & $10^{-4}$ & $10^{-5}$\\
\hline
AT, 256 & 4 & 57\% [145] & $34\%\to53\%$ [87] & n/a\\
 & 2 & 40\% [101] & $14\%\to32\%$ [35] & 5\% [13]\\
Ising, 2048 & 4 & 48\% [977] & 28\% [580] & 17\% [349]\\
 & 2 & 24\% [493] & 10\% [212] & 4\% [90]\\
Ising, 512 & 4 & $47\%\!\to\!59\%$\footnotemark[1] & $27\%\to46\%$ & $16\%\to27\%$\\
 & 2 & $23\%\!\to\!39\%$\footnotemark[1] & $10\%\to23\%$ & $4\%\to9\%$\\
\end{tabular}
\end{ruledtabular}
\footnotetext[1]{Lower bound: the smallest $\rc$ studied, $\rc=2$, already reaches this target.}
\end{table}

The practical question is how many qubits are saved for a chosen accuracy. We interpolated the fraction of qubits removed between neighboring values of $\rc$, linearly in $\log_{10}\dnin$, to find the fraction removed at a target $\dnin$ for each size. Figure~\ref{fig:resources}(a,b) and Table~\ref{tab:saved} show the result. At $D=4$ pSDRG removes about one half of the qubits at a target of $10^{-3}$ and about one third at $10^{-4}$. All curves run parallel to lines of a fixed fraction of the qubits, so the number of qubits saved at fixed accuracy grows in proportion to the system size over the range studied. Because $\dnin$ decreases with $L$, the fraction removed at a fixed target rises slowly with size. For the AT chain at $D=4$ and a target of $10^{-3}$ it is 52\% at 16 qubits and 57\% at 256 qubits, and the 95\% bootstrap interval of the difference is 0.7 to 8.5 percentage points; for the Ising chain at $D=4$ and $10^{-3}$ it is 42\% at 32 sites and 48\% at 2048 sites (interval 5.6 to 6.8 points). For the AT chain at $10^{-4}$ the rise, from 33\% to 34\%, is within the uncertainty. These numbers refer to the classical stage with an exact solution of the reduced chain; the error of the variational stage is added in Sec.~\ref{sec:vqe}.

\subsection{Error estimate and corrected energy for each chain}
\label{sec:estimate}

\begin{figure*}[t]
\includegraphics[width=0.95\textwidth]{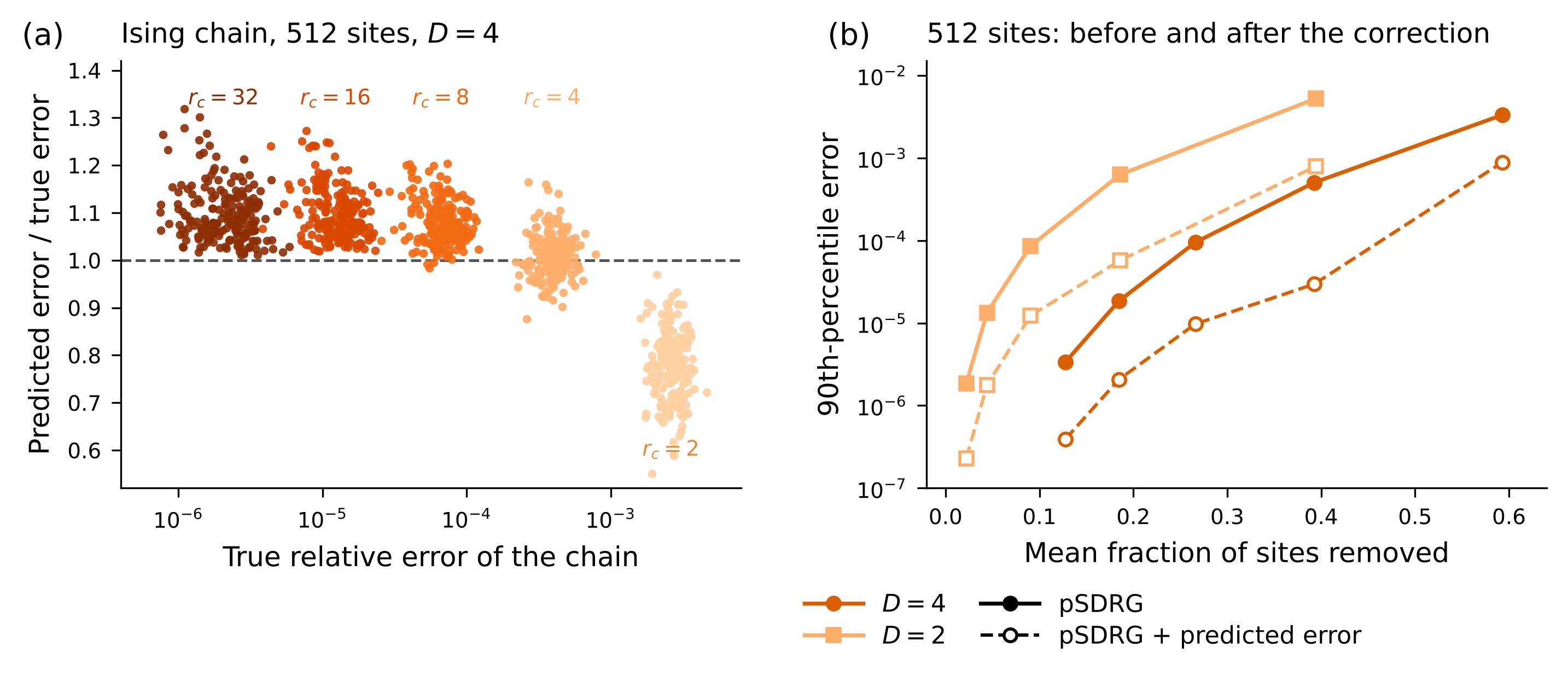}
\caption{Predicted error of individual Ising chains of 512 sites. (a) Ratio of the predicted error, Eq.~\eqref{eq:est} in its classical version, to the true error $(\Ex-\Eps)/|\Ex|$, versus the true error; one point per chain and $\rc$, $D=4$, 200 chains. (b) 90th percentile of the relative energy error versus the mean fraction of sites removed, before the correction (filled symbols, solid lines) and after the predicted error is added to the pSDRG energy (open symbols, dashed lines), for $D=4$ and $D=2$; along each curve $\rc$ decreases from 32 to 2 from left to right.}
\label{fig:estimate}
\end{figure*}

The error model used so far is statistical: it gives percentiles over disorder realizations. The expressions of Sec.~\ref{sec:budget} for the error of one decimation turn it into a prediction for each chain. We begin with the Ising chain and sum Eq.~\eqref{eq:resum} and its counterpart for bonds over all decimations of a chain,
\begin{equation}
\delta E_{\mathrm{est}}=\sum_{\mathrm{decimations}}\ \sum_{n}\frac{a_n^2\,e_n}{2s\,(s+e_n)},\quad e_n=v_n\langle O_n\rangle .
\label{eq:est}
\end{equation}
Here $s$ is the decimated field or coupling, $a_n$ are the two terms that connect it to its neighbors, and $e_n$ is the energy of the neighboring effective term, with coupling $v_n$ and operator $O_n$ ($X$ for a field, $ZZ$ for a coupling), in the chain that remains after the decimation. By the Hellmann--Feynman theorem, $\langle O_n\rangle$ is minus the derivative of the remaining energy with respect to $v_n$, and reverse-mode differentiation through the sequence of decimations gives it for every effective term at once. The only input is the set of expectation values $\langle X_j\rangle$ and $\langle Z_jZ_{j+1}\rangle$ of the reduced chain. We use two versions. In the classical version they are obtained by continuing SDRG to the end, so that the estimate is available before any quantum computation. In the measured version they are those of the reduced chain itself, which the variational stage measures in any case, because they are the terms of its Hamiltonian; here we take them from the exact solution.

\begin{table*}[t]
\caption{Error estimate for individual chains (classical version) and its use as a correction. Removed: mean fraction of qubits removed. Columns 5 to 9 describe the ratio of the predicted to the true error over the chains with at least one decimation: its median, its 10th and 90th percentiles, the share of chains with a ratio between 0.8 and 1.2, the share of chains in which the prediction has the sign of the true error, and the rank correlation $\rho$ between predicted and true error. Last columns: 90th-percentile error $\dnin$ before and after the prediction is added to the pSDRG energy, and their ratio (gain). Ising chain: Eq.~\eqref{eq:est}, 200 chains of 512 sites. AT chain: Eq.~\eqref{eq:estAT}, 200 chains of 128 rungs with DMRG reference energies, and the 200 chains of 6 rungs of the noise study with exact reference energies. For the chains of 6 rungs the last three columns also use only the chains with at least one decimation (200 at $\rc=4$, 187 at $\rc=8$); over all 200 chains the entries at $\rc=8$ are $5.2\times10^{-4}$, $3.4\times10^{-5}$, and 15. The 95\% bootstrap intervals of the gain, with the same chains resampled before and after the correction, lie above 3.4 in every resolved row; they lie within $-17\%$ and $+20\%$ of the gain for the Ising chain, within $-27\%$ and $+36\%$ for the AT chains of 128 rungs, and within $-39\%$ and $+59\%$ for the chains of 6 rungs.}
\label{tab:est}
\begin{ruledtabular}
\begin{tabular}{llrccccccccc}
 & & & & \multicolumn{5}{c}{Predicted error/true error} & \multicolumn{3}{c}{$\dnin$}\\
Chain & $D$ & $\rc$ & Removed & Median & 10\% to 90\% & Within 20\% & Sign & $\rho$ & Before & After & Gain\\
\hline
Ising, 512 sites & 4 & 2 & 59\% & 0.79 & 0.68 to 0.87 & 43\% & 100\% & 0.870 & $3.3\times10^{-3}$ & $8.8\times10^{-4}$ & 3.8\\
 &  & 4 & 39\% & 1.01 & 0.96 to 1.06 & 100\% & 100\% & 0.976 & $5.0\times10^{-4}$ & $3.0\times10^{-5}$ & 17\\
 &  & 8 & 27\% & 1.07 & 1.03 to 1.14 & 99\% & 100\% & 0.986 & $9.5\times10^{-5}$ & $9.7\times10^{-6}$ & 9.7\\
 &  & 16 & 18\% & 1.08 & 1.04 to 1.17 & 95\% & 100\% & 0.986 & $1.8\times10^{-5}$ & $2.1\times10^{-6}$ & 8.9\\
 &  & 32 & 13\% & 1.08 & 1.03 to 1.17 & 94\% & 100\% & 0.992 & $3.4\times10^{-6}$ & $3.9\times10^{-7}$ & 8.6\\
 & 2 & 2 & 39\% & 0.89 & 0.84 to 0.94 & 96\% & 100\% & 0.936 & $5.2\times10^{-3}$ & $7.9\times10^{-4}$ & 6.6\\
 &  & 4 & 19\% & 1.07 & 1.02 to 1.11 & 100\% & 100\% & 0.981 & $6.3\times10^{-4}$ & $5.7\times10^{-5}$ & 11\\
 &  & 8 & 9\% & 1.11 & 1.05 to 1.20 & 90\% & 100\% & 0.981 & $8.6\times10^{-5}$ & $1.2\times10^{-5}$ & 7.0\\
 &  & 16 & 4\% & 1.11 & 1.05 to 1.23 & 84\% & 100\% & 0.990 & $1.3\times10^{-5}$ & $1.8\times10^{-6}$ & 7.5\\
 &  & 32 & 2\% & 1.10 & 1.03 to 1.24 & 84\% & 100\% & 0.990 & $1.9\times10^{-6}$ & $2.3\times10^{-7}$ & 8.1\\
AT, 128 rungs & 4 & 4 & 60\% & 1.00 & 0.56 to 1.29 & 65\% & 95.5\% & 0.985 & $1.4\times10^{-3}$ & $2.1\times10^{-4}$ & 6.5\\
 &  & 8 & 40\% & 1.08 & 0.83 to 1.46 & 69\% & 96.5\% & 0.991 & $1.8\times10^{-4}$ & $2.3\times10^{-5}$ & 7.8\\
 &  & 16 & 27\% & 1.05 & 0.99 to 1.24 & 83\% & 98.0\% & 0.995 & $4.6\times10^{-5}$ & $3.8\times10^{-6}$ & 12\\
 &  & 32 & 19\% & 1.03 & 0.99 to 1.19 & 90\% & 99.5\% & 0.996 & $1.1\times10^{-5}$ & $7.5\times10^{-7}$\footnotemark[1] & n.r.\\
 & 2 & 4 & 40\% & 1.13 & 0.56 to 1.79 & 44\% & 94.0\% & 0.983 & $1.0\times10^{-3}$ & $2.3\times10^{-4}$ & 4.6\\
 &  & 8 & 19\% & 1.08 & 1.00 to 1.21 & 85\% & 98.0\% & 0.990 & $2.6\times10^{-4}$ & $2.9\times10^{-5}$ & 9.0\\
 &  & 16 & 9\% & 1.05 & 1.00 to 1.15 & 92\% & 99.5\% & 0.995 & $4.8\times10^{-5}$ & $3.8\times10^{-6}$ & 12\\
 &  & 32 & 5\% & 1.03 & 0.98 to 1.18 & 88\% & 98.5\% & 0.997 & $8.2\times10^{-6}$ & $5.2\times10^{-7}$\footnotemark[1] & n.r.\\
AT, 6 rungs & 4 & 4 & 60\% & 1.00 & 0.84 to 1.22 & 81\% & 97.5\% & 0.984 & $3.7\times10^{-3}$ & $2.0\times10^{-4}$ & 18\\
 &  & 8 & 43\% & 1.00 & 0.84 to 1.31 & 78\% & 96.8\% & 0.963 & $5.3\times10^{-4}$ & $3.8\times10^{-5}$ & 14\\
\end{tabular}
\end{ruledtabular}
\footnotetext[1]{Below the resolution of the reference energies, $8.1\times10^{-7}$; the gain is not resolved (n.r.).}
\end{table*}

We tested Eq.~\eqref{eq:est} on chains of 32 to 512 sites with the couplings of Sec.~\ref{sec:budget} (Table~\ref{tab:data}). Figure~\ref{fig:estimate}(a) and Table~\ref{tab:est} show the classical version at $L=512$. At $D=4$ and $\rc\ge8$ the predicted error exceeds the true one by 7\% to 8\% in the median, with a narrow distribution, and it falls below the true error in at most 1.5\% of the chains, in line with the upper bound that Eq.~\eqref{eq:resum} gives for a single neighbor. At $\rc=4$ the prediction is unbiased, and at $\rc=2$ it is too small by about one fifth: for small $\rc$, terms of higher order, which Eq.~\eqref{eq:est} does not contain, become visible. For $\rc\ge4$ the rank correlation between the predicted and the true error across chains is 0.98 to 0.99, and the prediction is within 20\% of the true error for at least 94\% of the chains at $D=4$ and 84\% at $D=2$. The measured version is slightly closer (median ratio 1.06 to 1.07 for $\rc\ge8$ at $D=4$). At $D=1$, where few terms are decimated, the median ratio is 1.11 to 1.14 for $\rc\ge4$ and the share of chains within 20\% is 56\% to 92\%.

Because the error has a fixed sign, the prediction can be added to the energy, $E_{\mathrm{corr}}=\Eps+\delta E_{\mathrm{est}}$. Figure~\ref{fig:estimate}(b) and the last columns of Table~\ref{tab:est} compare the error before and after this correction. At $D=4$ the 90th-percentile error falls by a factor of 17 at $\rc=4$ and of 8.6 to 9.7 for $\rc\ge8$; at $D=2$ the gain is 7 to 11 for $\rc\ge4$. At $D=1$, where the prediction is less precise, the gain is still 3.2 to 12.5 for $\rc=2$ to 32 (5.4 at $\rc=8$). With the measured version the gains at $D=4$ are 20 and 13 at $\rc=4$ and 8. The correction therefore buys qubits (Table~\ref{tab:saved}). At a target $\dnin=10^{-4}$ and $D=4$ the fraction of sites that can be removed at $L=512$ rises from 27\% to 46\%. At a target of $10^{-3}$, even $\rc=2$, which removes 59\% of the sites, is accurate enough after the correction.

\begin{figure*}[t]
\includegraphics[width=0.95\textwidth]{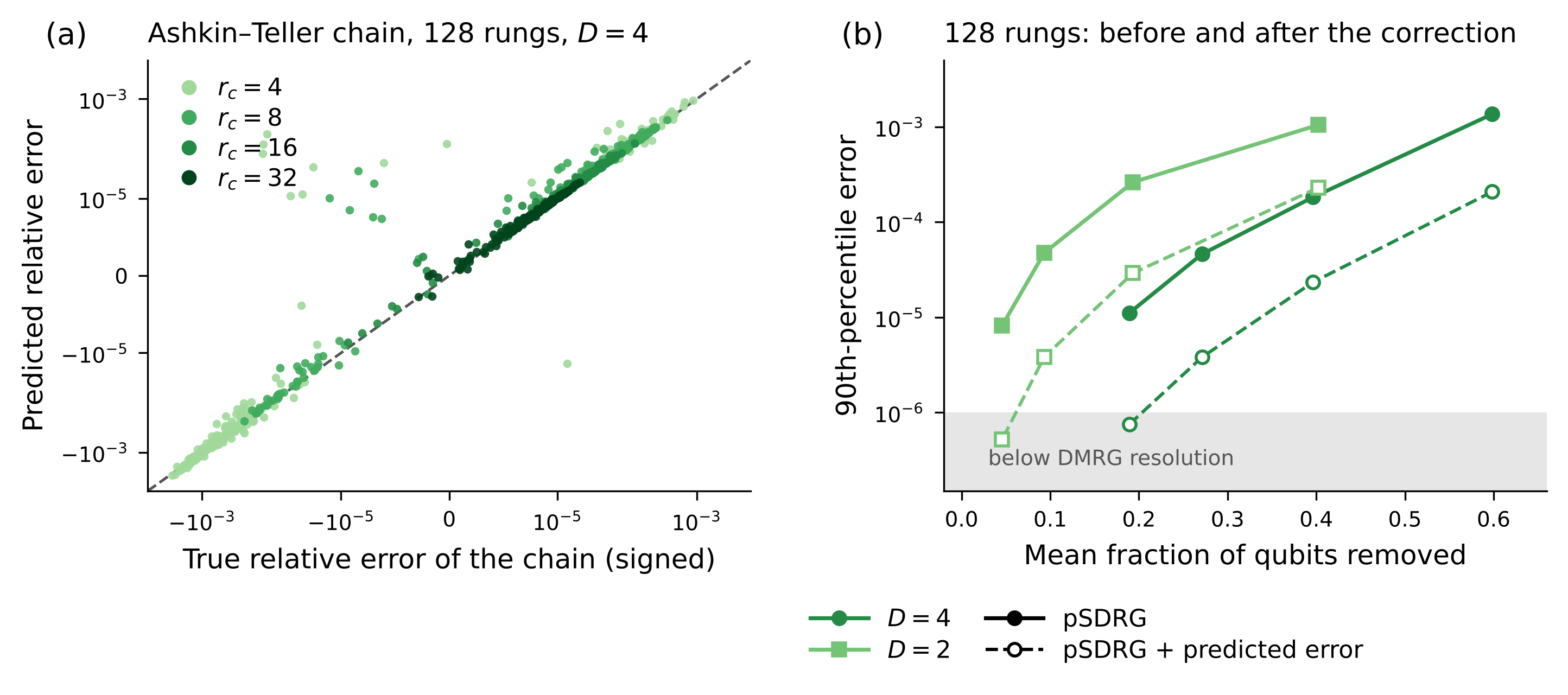}
\caption{Predicted error of individual Ashkin--Teller chains of 128 rungs (256 qubits). (a) Predicted error, Eq.~\eqref{eq:estAT} in its classical version, versus the true error $(\Ex-\Eps)/|\Ex|$ with its sign; one point per chain and $\rc$, $D=4$, 200 chains; the axes are linear between $\pm10^{-6}$ and logarithmic outside, and the dashed line marks equality. (b) 90th percentile of the relative energy error versus the mean fraction of qubits removed, before the correction (filled symbols, solid lines) and after the predicted error is added to the pSDRG energy (open symbols, dashed lines), for $D=4$ and $D=2$; along each curve $\rc$ decreases from 32 to 4 from left to right. Errors in the shaded band are below the resolution of the reference energies.}
\label{fig:estimateAT}
\end{figure*}

For the AT chain we proceed in the same way with the three terms of Eq.~\eqref{eq:thirdAT} and its dual. Because these terms partly cancel, all of their energy denominators have to be resummed together. As in Eq.~\eqref{eq:resum}, the excitation energy that an intermediate state costs on a neighbor is replaced by its mean value, $4e_n$. This replacement is an approximation, which is justified by the tests below and not by perturbation theory. With $e_n=v_n\langle O_n\rangle/3$, where $O_n$ is $g$ for a field and $b$ for a coupling,
\begin{equation}
\delta E_{\mathrm{est}}^{\mathrm{AT}}=\sum_{\mathrm{decimations}}\big(t_1+t_2+t_3\big),
\label{eq:estAT}
\end{equation}
\begin{align}
t_1&=\sum_{n}\frac{3a_n^2\,e_n}{4s\,(s+e_n)},\qquad t_2=-\sum_{n}\frac{3a_n^3}{8\,(s+e_n)^2},\nonumber\\
t_3&=-\frac{a_la_r\langle\tilde O\rangle}{8}\,\big(a_lw_l+a_rw_r\big),\\
w_l&=\frac{1}{(s+e_l)^2}+\frac{1}{(s+e_l)(s+e_l+e_r)}\nonumber\\
&\quad+\frac{1}{(s+e_r)(s+e_l+e_r)},
\end{align}
and $w_r$ follows from $w_l$ by exchanging $l$ and $r$. Here $n=l,r$ labels the two neighbors, $\tilde O$ is the operator of the generated term, and the three contributions to $w_l$ are the three orders in which two steps on the left neighbor and one on the right can occur. For $e_n\ll s$, Eq.~\eqref{eq:estAT} reduces to the sum of Eq.~\eqref{eq:thirdAT} over the decimations. The expectation values are obtained as for the Ising chain.

We tested the classical version of Eq.~\eqref{eq:estAT} on all AT chains of Sec.~\ref{sec:budget}, 8 to 128 rungs, whose reference energies are already known [\figref{fig:estimateAT}(a) and Table~\ref{tab:est}]. At 128 rungs and $D=4$ the median ratio of the predicted to the true error is between 1.00 and 1.08, and the prediction has the correct sign in at least 95.5\% of the chains, although the sign of the true error changes between $\rc=4$ and $\rc\ge8$ (Sec.~\ref{sec:sizeerr}). The rank correlation between predicted and true error is at least 0.985. The distribution of the ratio is wider than for the Ising chain, in particular at $\rc=4$, as expected for a sum of terms of opposite sign: the prediction is within 20\% of the true error for 65\% to 90\% of the chains at $D=4$ and, for $\rc\ge8$, for 85\% to 92\% at $D=2$ and 74\% to 84\% at $D=1$. Without the resummation the estimate fails: the plain third-order sum overestimates the error by a median factor of about 2 for $\rc\ge8$, and at $D=2$ and 4 it then raises the 90th-percentile error instead of lowering it.

Adding the prediction to the energy, $E_{\mathrm{corr}}=\Eps+\delta E_{\mathrm{est}}^{\mathrm{AT}}$, lowers the 90th-percentile error at 128 rungs by a factor of 6.5 to 12 at $D=4$, of 4.6 to 12 at $D=2$, and of 5.5 to 12 at $D=1$ for $\rc\le16$ [\figref{fig:estimateAT}(b) and Table~\ref{tab:est}]. At $\rc=32$ the corrected error is at the resolution of the reference energies and is not resolved. The corrected 90th-percentile error at $\rc=8$ and $D=4$ does not grow with size (last column of Table~\ref{tab:sizeclass}). In terms of qubits, at a target $\dnin=10^{-4}$ the fraction that can be removed at 128 rungs rises from 34\% to 53\% at $D=4$ and from 14\% to 32\% at $D=2$ (Table~\ref{tab:saved}).

A test without any uncertainty of the reference is possible for the 12-qubit chains of Sec.~\ref{sec:vqe}, where the full and the reduced chains are diagonalized exactly (last rows of Table~\ref{tab:est}); these chains are an independent test (Appendix~\ref{app:numerics}). There the correction lowers the 90th-percentile error at $D=4$ by a factor of 18 at $\rc=4$ and of 14 at $\rc=8$. The measured version, with the exact expectation values of the reduced chain, gives factors of 17 and 11 and is thus no better than the classical one. For chains longer than 10 rungs we tested the classical version only. The correction applied to the variational results of Sec.~\ref{sec:ladder} (Table~\ref{tab:corr}) is the classical version; it needs no measured quantity, so shot noise does not enter it.

\section{Observables other than the energy}
\label{sec:observables}

A reduction that preserves the energy could still distort the state. We tested local and long-range observables of the Ising chain, where both the exact values and the pSDRG predictions can be computed for long chains. We did not test observables of the AT chain.

\textit{Exact values.} Let $B$ be the $L\times L$ lower bidiagonal matrix with diagonal $h_i$ and subdiagonal $J_i$, $B=USV^{\mathsf T}$ its singular value decomposition, and $G=UV^{\mathsf T}$ its orthogonal polar factor. Then $\langle X_i\rangle=G_{ii}$ and $\langle Z_iZ_{i+1}\rangle=G_{i+1,i}$, by the Hellmann--Feynman theorem applied to $\Ex=-\sum_ks_k$, and by Wick's theorem $\langle Z_aZ_b\rangle$ for $a<b$ is the determinant of the $(b-a)\times(b-a)$ block of $G$ with rows $a+1,\dots,b$ and columns $a,\dots,b-1$~\cite{Lieb1961,Young1996}. At strong disorder the chain has single-particle energies far below double precision. A standard dense singular value decomposition mixes these modes and gives wrong long-range correlations. We therefore use the LAPACK routine \texttt{dbdsqr}, which computes the singular values and vectors of a bidiagonal matrix to high relative accuracy~\cite{Demmel1990}, and we checked it against an 80-digit calculation. The sign of a determinant can still be flipped by a mode below machine precision; we take its magnitude, which is correct because $\langle Z_aZ_b\rangle\ge0$ for ferromagnetic couplings, as follows from Griffiths' inequality~\cite{Griffiths1967} after the chain is mapped to a classical ferromagnetic Ising model in one higher dimension~\cite{Suzuki1976}.

\textit{pSDRG values.} Local observables follow from the pSDRG energy by the Hellmann--Feynman theorem, $\langle X_i\rangle_{\mathrm{pSDRG}}=-\partial\Eps/\partial h_i$ and $\langle Z_iZ_{i+1}\rangle_{\mathrm{pSDRG}}=-\partial\Eps/\partial J_i$, which we evaluate by reverse-mode differentiation through the sequence of decimations and the exact reduced-chain energy. For two-point functions we carry each $Z$ operator through the decimations to first order: a site decimation maps $Z_i\to(J_{i-1}Z_{i-1}+J_iZ_{i+1})/h_i$, and a bond decimation maps $Z_i$ and $Z_{i+1}$ to the $Z$ operator of the new cluster. The mapped operators are evaluated exactly in the reduced chain.

\begin{figure*}[t]
\includegraphics[width=\textwidth]{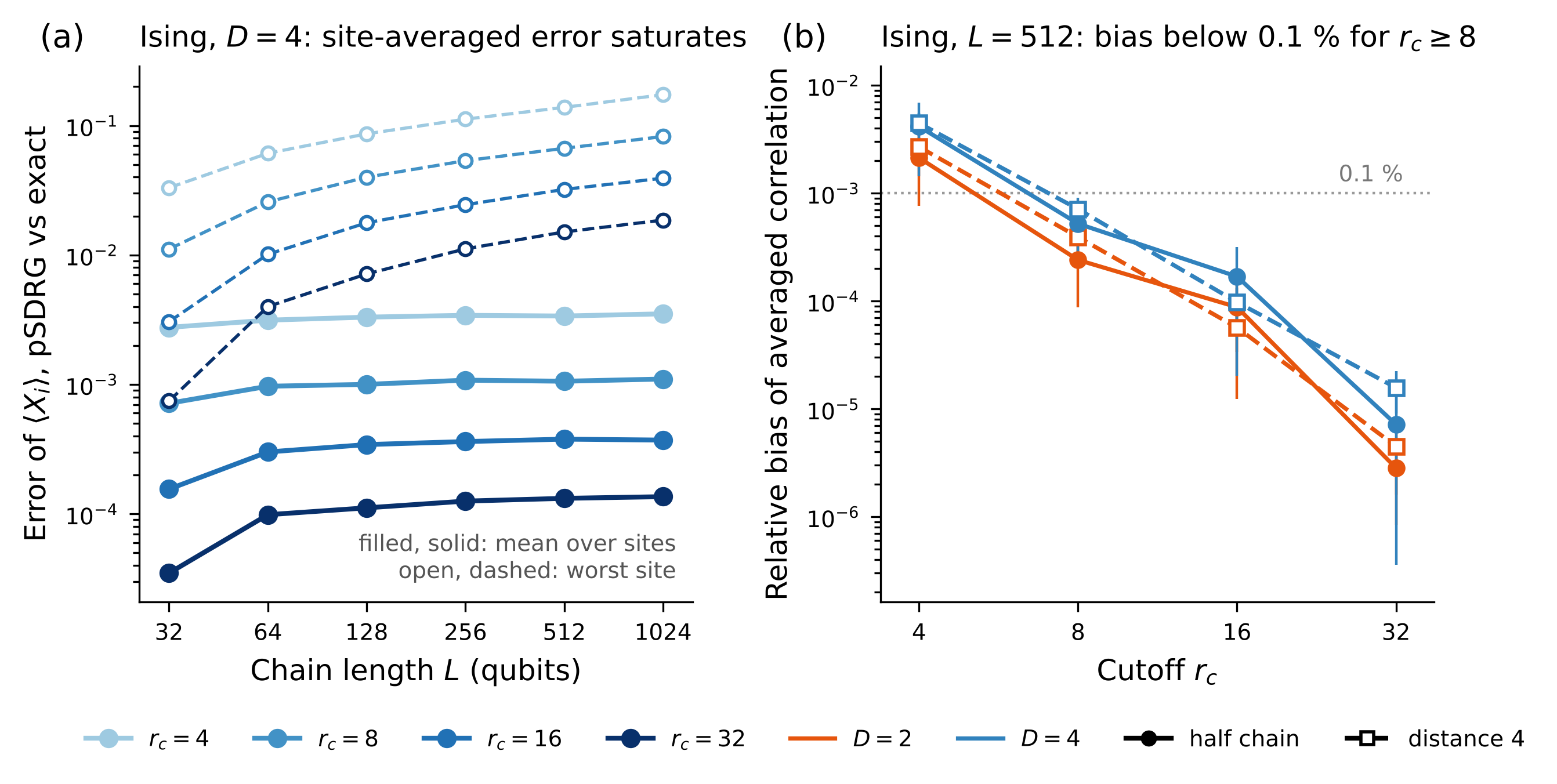}
\caption{Observables of the Ising chain from pSDRG compared with exact free-fermion values; 1000 chains per point for $L\le512$ and 200 at $L=1024$. (a) $D=4$: median over chains of the site-averaged error (solid lines) and of the largest single-site error (dashed lines) of $\langle X_i\rangle$. (b) $L=512$: relative bias of the disorder-averaged half-chain and distance-4 correlations; bars are two standard errors of the paired difference; the dotted line marks $0.1\%$.}
\label{fig:obs}
\end{figure*}

\begin{table}[t]
\caption{Accuracy of Ising observables from pSDRG at $D=4$ (data of \figref{fig:obs}). First two rows: absolute error of $\langle X_i\rangle$ at $L=1024$, averaged over the sites of a chain and for the worst site of a chain (median over 200 chains). Last two rows: relative bias of the disorder-averaged correlations at $L=512$ (1000 chains). All entries are in units of $10^{-3}$.}
\label{tab:obs}
\begin{ruledtabular}
\begin{tabular}{lcccc}
 & $\rc=4$ & $\rc=8$ & $\rc=16$ & $\rc=32$\\
\hline
$\langle X_i\rangle$, site average & 3.5 & 1.1 & 0.37 & 0.14\\
$\langle X_i\rangle$, worst site & 170 & 82 & 39 & 19\\
$\langle Z_{L/4}Z_{3L/4}\rangle$ & 4.2 & 0.52 & 0.17 & 0.007\\
$\langle Z_{L/2}Z_{L/2+4}\rangle$ & 4.5 & 0.71 & 0.098 & 0.016\\
\end{tabular}
\end{ruledtabular}
\end{table}

Figure~\ref{fig:obs} and Table~\ref{tab:obs} summarize the comparison for the chains listed in Table~\ref{tab:data}, which have the same couplings as in Sec.~\ref{sec:budget}. At $D=4$ and $L=1024$ the absolute error of $\langle X_i\rangle$ averaged over the sites of a chain (median over chains) is $1.1\times10^{-3}$ at $\rc=8$ and decreases as $\rc^{-1.6}$. It grows with $L$ for short chains and saturates for $L\gtrsim128$: at $\rc=8$ it is $7.2\times10^{-4}$ at $L=32$ and $(1.0$--$1.1)\times10^{-3}$ from $L=128$ to 1024. The errors of $\langle Z_iZ_{i+1}\rangle$ are of the same size.

The disorder-averaged correlations across half the chain, $\langle Z_{L/4}Z_{3L/4}\rangle$, and at distance four, $\langle Z_{L/2}Z_{L/2+4}\rangle$, agree with the exact ones to better than $0.1\%$ for $\rc\ge8$ at all sizes and disorder strengths: the largest relative bias is $5.8\times10^{-4}$ for the half-chain correlation and $9.0\times10^{-4}$ at distance four. The bias is small but systematic: pSDRG overestimates the correlations in 94\% (half chain) and 99\% (distance four) of the combinations of $D$, $L$, and $\rc$, and at $D=4$ and $\rc=8$ the bias amounts to 1.2 to 4.8 standard errors for the half-chain correlation and 2.7 to 7.3 at distance four.

Individual sites are less accurate. At $\rc=8$ the largest error of $\langle X_i\rangle$ in a chain is 0.082 in the median over chains (Table~\ref{tab:obs}), and it grows roughly as $L^{0.5}$, because longer chains contain more sites next to a decimated strong term. Thus pSDRG keeps site-averaged and disorder-averaged observables of the Ising chain accurate, while single sites next to a decimated strong term can be off by about 0.08 in $\langle X_i\rangle$ (the worst site of a chain, in the median over chains). The end-to-end correlation $\langle Z_1Z_L\rangle$ is not a useful benchmark at these sizes, because its disorder average is dominated by rare chains (it is $1.4\times10^{-13}$ at $D=4$ and $L=1024$).

\textit{Lowest excitation energy.} The energy and the observables above are dominated by high and intermediate energy scales. The low-energy scale of the chain is its lowest single-particle excitation energy, $2\sigma_{\min}$, where $\sigma_{\min}$ is the smallest singular value of the bidiagonal matrix with diagonal $h_i$ and superdiagonal $J_i$. At the critical point it is exponentially small, with a median of $1.3\times10^{-62}$ for 512 sites at $D=4$. For 200 such chains the reduced chain at $\rc=8$ reproduces it with a relative error of $3.5\times10^{-4}$ in the median and $3.5\times10^{-3}$ at the 90th percentile; at $\rc=16$ the median is $1.7\times10^{-5}$, and at $D=2$ and $\rc=8$ the two values are $1.2\times10^{-4}$ and $2.7\times10^{-3}$. At $\rc=8$ the values for 50 chains of 2048 sites agree with these within a factor of 1.4. The reduced chain overestimates this energy in every chain at $\rc\le8$. Thus pSDRG keeps the energy scale of the infinite-randomness fixed point, not only the total energy.

\section{Variational stage under noise}
\label{sec:vqe}

\subsection{Ansatz and optimization}

The reduced chain is passed to a VQE with a Hamiltonian variational ansatz (HVA)~\cite{Wecker2015,Ho2019,Wiersema2020}. The initial state is the ground state of the field terms, $|{+}\rangle^{\otimes n}$. Each of the $p$ layers applies $\exp(-i\sum_i\gamma_{\ell,i}b_i)$ and then $\exp(-i\sum_i\beta_{\ell,i}g_i)$, where for the Ising chain $b_i=Z_iZ_{i+1}$ and $g_i=X_i$. The standard HVA uses two angles per layer, $\gamma_{\ell,i}=\gamma_\ell J_i$ and $\beta_{\ell,i}=\beta_\ell h_i$. In a noise-free pilot study it failed on disordered chains: for 20 AT chains of 16 qubits at $D=4$ and $p=6$ the median error was $8.6\times10^{-3}$ and the 90th percentile 0.21. We therefore use one angle per bond and one per site (or rung) in every layer. For a chain of $n$ sites or rungs this multi-angle HVA has
\begin{equation}
N_\theta=p\,(2n-1)
\end{equation}
angles. It conserves the parities, and a layer with all angles zero is the identity, so adding a layer cannot raise the optimal energy.

The angles are optimized without noise by state-vector simulation in the tapered sector, with the limited-memory Broyden--Fletcher--Goldfarb--Shanno algorithm with bounds (L-BFGS-B) and exact gradients from the adjoint method. The circuit is grown layer by layer: the optimum at depth $p-1$, extended by a layer of zero angles, is one of three starting points at depth $p$. The same angles are then used in the noisy circuits. The circuits act on the untapered qubits, so that parity violations caused by noise can be detected, and are transpiled with Qiskit~\cite{JavadiAbhari2024} to the gate set $\{\mathrm{CNOT},R_z,\sqrt X,X\}$ on a line of qubits, where CNOT is the controlled-NOT gate. The CNOT counts quoted below are those after transpilation and include the gates needed for the three-body and four-body terms of the AT chain on a line. For the Ising chain the count is at most $2p(n-1)$.

\subsection{Noise model and error mitigation}

The noise model is a two-qubit depolarizing channel of strength $\pt$ after every CNOT gate and a single-qubit depolarizing channel of strength $\pt/10$ after every $\sqrt X$ and $X$ gate, with $\pt=10^{-3}$ and $3\times10^{-3}$. The $R_z$ gates are noiseless, and there are no readout errors, idle errors, or crosstalk. All noisy circuits are simulated as exact density matrices with Qiskit Aer, so that no sampling error enters the comparison.

Two error-mitigation steps follow~\cite{Cai2023}. Symmetry verification~\cite{BonetMonroig2018,McArdle2019} projects onto the correct parity sector, $E_{\mathrm{sv}}=\mathrm{Tr}(\Pi\rho H)/\mathrm{Tr}(\Pi\rho)$, with $\Pi=(1+P_1)(1+P_2)/4$ for the AT chain and $\Pi=(1+P)/2$ for the Ising chain. Zero-noise extrapolation (ZNE)~\cite{Temme2017,Kandala2019} replaces every CNOT of the transpiled circuit by $\lambda=1$, 3, or 5 CNOT gates and extrapolates $E_{\mathrm{sv}}(\lambda)$ to $\lambda=0$. We use the linear extrapolation through $\lambda=1$ and 3, $E_{\mathrm{sv}}(0)=[3E_{\mathrm{sv}}(1)-E_{\mathrm{sv}}(3)]/2$. Richardson extrapolation through all three points gave a larger median error in 10 of the 12 cases of Table~\ref{tab:ladder} and is not used. A mitigated energy is not variational: the extrapolated energy lies below $\Ex$ in 11\% to 73\% of the chains, depending on the case, and for the Ising chain $E_{\mathrm{shift}}$ alone already makes $\Eps$ lie below $\Ex$. The extrapolation can therefore also overshoot. At $D=4$ the mitigated error is smaller than the noise-free error of the same circuit in 15\% to 63\% of the chains with a circuit, and for the full AT chain at $\pt=3\times10^{-3}$ even the median mitigated error lies below the noise-free one (Table~\ref{tab:ladder}).

We compare the full chain and the pSDRG-reduced chain on the same disorder realizations: 200 chains of 12 qubits (12 Ising sites or 6 AT rungs) for each model and for $D=2$ and 4, with depths $p\le4$ for the Ising chain and $p\le2$ for the AT chain. For each model, disorder strength, noise strength, and target (full chain, $\rc=8$, or $\rc=4$) we report the depth with the smallest median mitigated error over the 200 chains. This depth is selected after the fact; \figref{fig:resources}(c,d) shows all depths.

\subsection{From the ideal circuit to the mitigated energy}
\label{sec:ladder}

\begin{table*}[t]
\caption{Cost and accuracy of the variational stage for 12-qubit chains at $D=4$; all 200 chains per row; exact density matrices. Columns: depth $p$ with the smallest median mitigated error; mean number of qubits in the circuit (before tapering); mean number of angles; median number of CNOT gates after transpilation; median total error $\dmed$ of the noise-free circuit (ideal), of the noisy circuit without mitigation (raw), with symmetry verification (SV), and with symmetry verification and linear zero-noise extrapolation (SV+ZNE); and the 90th percentile $\dnin$ of the first and of the last. Errors are in units of $10^{-3}$ and are total errors with respect to the full chain. For comparison, full SDRG without any circuit has $\dmed=14\times10^{-3}$ (Ising) and $6.5\times10^{-3}$ (AT) on the same chains.}
\label{tab:ladder}
\begin{ruledtabular}
\begin{tabular}{lllcccccccccc}
 & & & & & & & \multicolumn{4}{c}{$\dmed$ ($10^{-3}$)} & \multicolumn{2}{c}{$\dnin$ ($10^{-3}$)}\\
Model & $\pt$ & Target & $p$ & Qubits & Angles & CNOTs & ideal & raw & SV & SV+ZNE & ideal & SV+ZNE\\
\hline
Ising & $10^{-3}$ & full & 3 & 12.0 & 69 & 64 & 0.026 & 14 & 6.9 & 0.20 & 4.7 & 4.6\\
 & & $\rc=8$ & 3 & 8.5 & 48 & 42 & 0.053 & 8.4 & 4.1 & 0.091 & 0.58 & 0.67\\
 & & $\rc=4$ & 3 & 6.9 & 39 & 30 & 0.22 & 5.4 & 2.5 & 0.21 & 1.5 & 1.4\\
 & $3\times10^{-3}$ & full & 2 & 12.0 & 46 & 40 & 0.29 & 26 & 14 & 1.0 & 21 & 20\\
 & & $\rc=8$ & 2 & 8.5 & 32 & 26 & 0.10 & 16 & 7.8 & 0.27 & 4.2 & 4.1\\
 & & $\rc=4$ & 2 & 6.9 & 26 & 20 & 0.31 & 11 & 5.2 & 0.31 & 1.8 & 1.7\\
AT & $10^{-3}$ & full & 2 & 12.0 & 22 & 152 & 0.0097 & 45 & 19 & 0.40 & 5.6 & 5.8\\
 & & $\rc=8$ & 2 & 6.9 & 12 & 73 & 0.078 & 19 & 8.3 & 0.41 & 0.86 & 1.1\\
 & & $\rc=4$ & 2 & 4.8 & 8 & 55 & 0.48 & 12 & 6.0 & 0.78 & 4.0 & 4.1\\
 & $3\times10^{-3}$ & full & 1 & 12.0 & 11 & 66 & 3.1 & 60 & 28 & 2.2 & 76 & 75\\
 & & $\rc=8$ & 1 & 6.9 & 6 & 34 & 0.71 & 28 & 14 & 1.0 & 37 & 37\\
 & & $\rc=4$ & 2 & 4.8 & 8 & 55 & 0.48 & 34 & 16 & 1.3 & 4.0 & 4.2\\
\end{tabular}
\end{ruledtabular}
\end{table*}

Table~\ref{tab:ladder} follows the energy error from the ideal circuit to the mitigated result at $D=4$, together with the cost of each circuit. Four points stand out.

First, without mitigation the full-chain circuits do not improve on the classical baseline. Their raw median errors are as large as or larger than those of full SDRG, which needs no quantum computer (caption of Table~\ref{tab:ladder}). The raw errors of the reduced chains are smaller than those of the full chains but still of this order. Symmetry verification halves the raw error, and ZNE lowers it by another factor of 8 to 48. Only the mitigated energies, with median errors of $10^{-4}$ to $2\times10^{-3}$, are clearly more accurate than full SDRG.

Second, the reduced chains are cheaper. At $\rc=8$ pSDRG leaves on average 8.5 of the 12 Ising qubits and 6.9 of the 12 AT qubits. At equal depth the median ratio of CNOT gates, reduced over full, is 0.65 to 0.67 for the Ising chain and 0.48 to 0.52 for the AT chain at $D=4$; at $D=2$, where fewer terms are decimated, it is 0.89 to 0.91 and 0.79 to 0.81. In 23 of the 200 AT chains at $D=4$ and $\rc=8$ (51 at $\rc=4$) pSDRG decimates the entire chain, and no circuit is needed (the same happens in one Ising chain at $\rc=4$). These chains are included in Table~\ref{tab:ladder} with their classical pSDRG error.

Third, in the noise-free limit the full chain is the more accurate one at the depths that are best at $\pt=10^{-3}$, because the reduced chain cannot be more accurate than the pSDRG error. With noise this order is reversed or removed. For the Ising chain the mitigated median error of the $\rc=8$ chain is 2.2 times smaller than that of the full chain at $\pt=10^{-3}$ and 3.7 times smaller at $3\times10^{-3}$. For the AT chain the two medians are equal at $\pt=10^{-3}$, and the reduced chain is 2.2 times more accurate at $3\times10^{-3}$.

Fourth, the 90th percentile improves more than the median: by a factor of 7.0 (Ising) and 5.2 (AT) at $\pt=10^{-3}$, and by 4.8 and 2.0 at $3\times10^{-3}$. The share of chains that reach a total error of $10^{-3}$ [\figref{fig:resources}(c,d)] makes the same point. At $\pt=3\times10^{-3}$ it is 50\% for the $\rc=8$ AT chains against 28\% for the full ones, and 82\% against 50\% for the Ising chain, with 52\% and 65\% of the CNOT gates. Deeper full circuits become worse at this noise level. The 90th percentile is, however, not set by the noise. It is already present in the optimized noise-free circuits: for the full chains the noise-free 90th percentile is within 6\% of the mitigated one in all four cases (last two columns of Table~\ref{tab:ladder}). The smaller 90th percentile of the reduced chains therefore shows that the multi-angle HVA at a fixed depth represents the shorter chain better.

Deeper circuits close this gap on the full chain, but at a cost that the noise does not allow. Optimized without noise on the 200 full AT chains, the HVA reaches a 90th percentile of $5.6\times10^{-3}$ at $p=2$, $3.6\times10^{-4}$ at $p=3$, and $2.4\times10^{-5}$ at $p=4$, and a total error below $10^{-3}$ in 77\%, 93\%, and 98\% of the chains. The full chain thus needs $p=3$, with about 240 CNOT gates, to fall below the noise-free 90th percentile of the $\rc=8$ chain at $p=2$, $0.86\times10^{-3}$ with 73 CNOT gates. Under noise, circuits of this size are far less accurate than the shallow ones of Table~\ref{tab:ladder}. Section~\ref{sec:rga} shows that another circuit removes most of this difference for the Ising chain.

\begin{table*}[t]
\caption{Effect of the classical correction of Sec.~\ref{sec:estimate} on the reduced 12-qubit chains at $D=4$ (200 chains per row; depth $p$ as in Table~\ref{tab:ladder}). Each entry gives the error without $\to$ with the predicted error added to the energy, in units of $10^{-3}$: median $\dmed$ of the noise-free circuit (ideal) and after symmetry verification and linear ZNE (SV+ZNE), and the 90th percentile $\dnin$ of the latter.}
\label{tab:corr}
\begin{ruledtabular}
\begin{tabular}{lllcccc}
 & & & & $\dmed$ & $\dmed$ & $\dnin$\\
Model & Target & $\pt$ & $p$ & ideal & SV+ZNE & SV+ZNE\\
\hline
Ising & $\rc=8$ & $10^{-3}$ & 3 & 0.053 $\to$ 0.0087 & 0.091 $\to$ 0.088 & 0.67 $\to$ 0.50\\
 &  & $3\times10^{-3}$ & 2 & 0.10 $\to$ 0.028 & 0.27 $\to$ 0.26 & 4.1 $\to$ 4.3\\
 & $\rc=4$ & $10^{-3}$ & 3 & 0.22 $\to$ 0.034 & 0.21 $\to$ 0.091 & 1.4 $\to$ 0.52\\
 &  & $3\times10^{-3}$ & 2 & 0.31 $\to$ 0.060 & 0.31 $\to$ 0.17 & 1.7 $\to$ 0.80\\
AT & $\rc=8$ & $10^{-3}$ & 2 & 0.078 $\to$ 0.0048 & 0.41 $\to$ 0.36 & 1.1 $\to$ 1.1\\
 &  & $3\times10^{-3}$ & 1 & 0.71 $\to$ 0.25 & 1.0 $\to$ 0.82 & 37 $\to$ 37\\
 & $\rc=4$ & $10^{-3}$ & 2 & 0.48 $\to$ 0.022 & 0.78 $\to$ 0.30 & 4.1 $\to$ 1.1\\
 &  & $3\times10^{-3}$ & 2 & 0.48 $\to$ 0.022 & 1.3 $\to$ 0.60 & 4.2 $\to$ 2.9\\
\end{tabular}
\end{ruledtabular}
\end{table*}

The classical correction of Sec.~\ref{sec:estimate} can be added to the energies of the reduced chains in Table~\ref{tab:ladder} at no cost in gates or measurements (Table~\ref{tab:corr}). At $\rc=4$, where the pSDRG error is comparable to the residual noise, it lowers the noise-free median error by a factor of 5.2 to 6.5 for the Ising chain and of 22 for the AT chain, and the mitigated median error by a factor of about 2 at both noise strengths. At $\rc=8$ the pSDRG error is already below the residual noise, and the mitigated median changes by less than 6\% (Ising) and 20\% (AT). With the correction, the $\rc=4$ Ising chains, which need 30 and 20 CNOT gates at the two noise levels against 64 and 40 for the full chain, reach a mitigated median error 2.2 and 5.9 times smaller than that of the full chain. The other entries of Table~\ref{tab:ladder} and the statistics below are given without the correction.

\subsection{Paired comparison}

\begin{figure*}[t]
\includegraphics[width=0.9\textwidth]{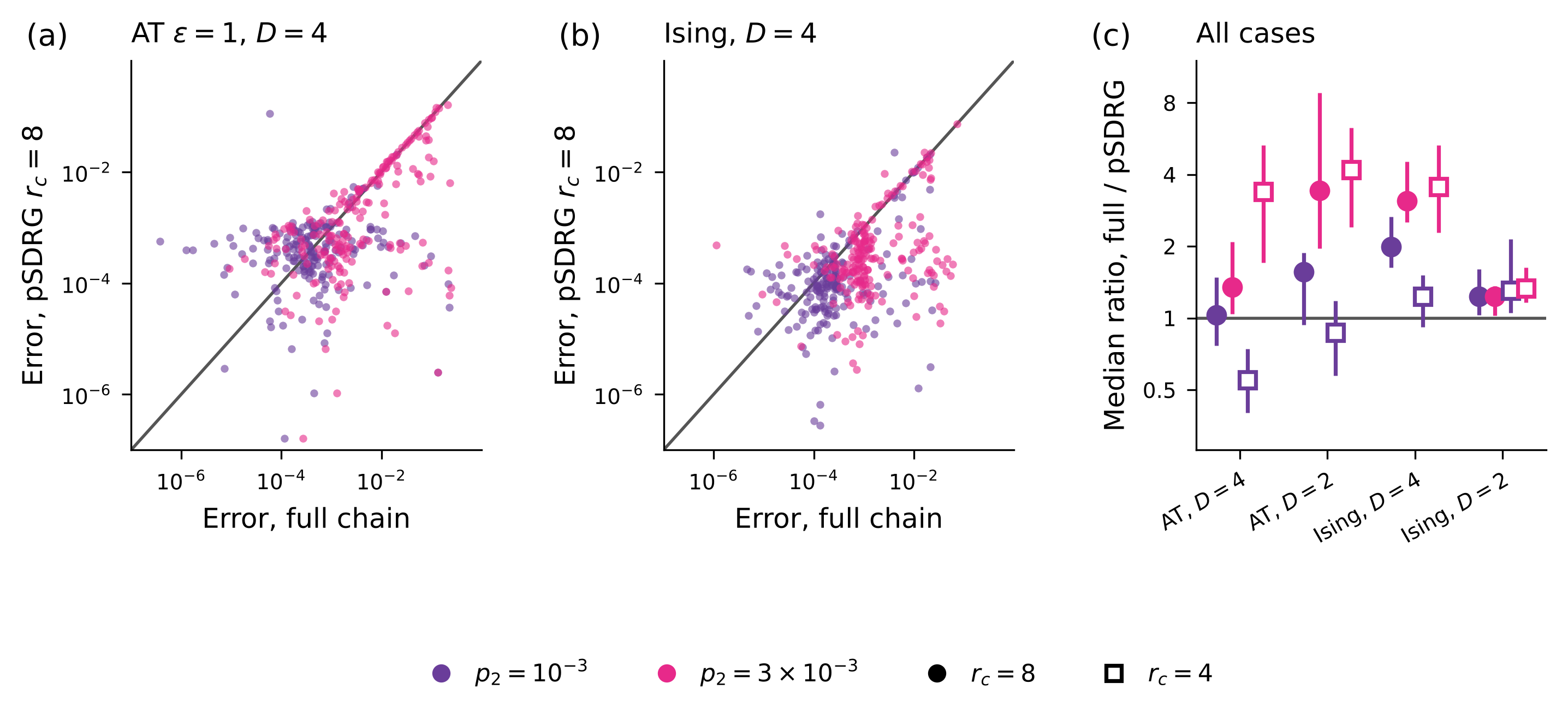}
\caption{Full chain versus pSDRG under depolarizing noise, after symmetry verification and linear zero-noise extrapolation; 12 qubits, exact density matrices, depth chosen as in Table~\ref{tab:ladder}; only chains in which pSDRG removes qubits are included. (a,b) Total relative energy error of each chain for $D=4$ and $\rc=8$, for the AT chain (187 chains) and the Ising chain (193 chains); points below the diagonal are chains in which pSDRG is more accurate. (c) Median over chains of the per-chain error ratio full/pSDRG with 95\% bootstrap intervals, for both models, $D=2$ and 4, $\rc=8$ (filled symbols) and $\rc=4$ (open symbols), and both noise strengths; values above 1 favor pSDRG.}
\label{fig:noisy}
\end{figure*}

\begin{table*}[t]
\caption{Paired comparison of the full chain and pSDRG after symmetry verification and linear ZNE; 12 qubits, 200 chains per model and $D$, exact density matrices, depth chosen as in Table~\ref{tab:ladder}. Only the chains that pSDRG changes are used; their number is given in the column ``Chains.'' Ratio: median over chains of the error ratio full/pSDRG [95\% bootstrap interval]; Win: share of chains in which pSDRG is more accurate; $\dnin$: 90th-percentile error in units of $10^{-3}$, full $\to$ pSDRG.}
\label{tab:noise}
\begin{ruledtabular}
\begin{tabular}{llcccccccc}
 & & \multicolumn{4}{c}{$\rc=8$} & \multicolumn{4}{c}{$\rc=4$}\\
 & $\pt$ & Chains & Ratio & Win & $\dnin$ & Chains & Ratio & Win & $\dnin$ \\
\hline
AT, $D=4$ & $10^{-3}$ & 187 & 1.03 [0.77, 1.48] & 51\% & $5.9\to1.1$ & 200 & 0.55 [0.40, 0.74] & 36\% & $5.8\to4.1$\\
 & $3\times10^{-3}$ & 187 & 1.34 [1.04, 2.08] & 59\% & $78\to32$ & 200 & 3.4 [1.71, 5.30] & 69\% & $75\to4.2$\\
AT, $D=2$ & $10^{-3}$ & 136 & 1.56 [0.94, 1.88] & 57\% & $14\to1.9$ & 181 & 0.87 [0.57, 1.18] & 47\% & $27\to4.8$\\
 & $3\times10^{-3}$ & 136 & 3.4 [1.96, 8.82] & 74\% & $84\to4.6$ & 181 & 4.2 [2.41, 6.30] & 71\% & $82\to5.7$\\
Ising, $D=4$ & $10^{-3}$ & 193 & 1.99 [1.63, 2.66] & 73\% & $4.9\to0.65$ & 200 & 1.23 [0.92, 1.51] & 56\% & $4.6\to1.4$\\
 & $3\times10^{-3}$ & 193 & 3.1 [2.53, 4.53] & 80\% & $20\to3.8$ & 200 & 3.6 [2.29, 5.31] & 77\% & $20\to1.7$\\
Ising, $D=2$ & $10^{-3}$ & 143 & 1.23 [1.03, 1.61] & 66\% & $13\to9.1$ & 176 & 1.30 [1.05, 2.14] & 61\% & $13\to2.2$\\
 & $3\times10^{-3}$ & 143 & 1.23 [1.02, 1.36] & 61\% & $28\to20$ & 176 & 1.34 [1.16, 1.63] & 69\% & $25\to15$\\
\end{tabular}
\end{ruledtabular}
\end{table*}

Medians over all chains hide how the two estimates compare chain by chain. Table~\ref{tab:noise} and \figref{fig:noisy} therefore give paired statistics, restricted to the chains in which pSDRG removes at least one qubit. At $\rc=8$ these are 187 of the 200 AT chains and 193 of the 200 Ising chains at $D=4$, and 136 and 143 of 200 at $D=2$. In the remaining chains the two estimates are identical.

At $\rc=8$ the median per-chain ratio of the full-chain error to the pSDRG error is above 1 in all eight cases, and its 95\% interval lies above 1 in six of them. The two exceptions, both for the AT chain at $\pt=10^{-3}$, are cases in which the two errors are statistically indistinguishable. For the Ising chain at $D=4$ the ratio is 1.99 at $\pt=10^{-3}$ and 3.1 at $3\times10^{-3}$. The gain depends on the disorder strength: for the Ising chain at $D=2$ the ratio is only 1.23 and the 90th percentile improves by a factor of 1.4 to 1.5, against 5.3 to 7.6 at $D=4$. For 23 of the 200 AT chains at $D=4$, pSDRG at $\rc=8$ removes every term, so that no quantum computation is needed; their error is that of the classical stage (median $1.1\times10^{-4}$). These chains are included in all statistics. Without them the median ratio for the AT chain at $D=4$ is 0.85 (0.69 to 1.29) at $\pt=10^{-3}$ and 1.10 (0.99 to 1.52) at $3\times10^{-3}$, so the median advantage at the larger noise strength rests partly on them, while the 90th percentiles change by less than 20\%.

The per-chain comparison in \figref{fig:noisy}(a,b) shows where the gain comes from. Among the quarter of the chains with the largest full-chain error, pSDRG is more accurate in 79\% (AT) and 86\% (Ising) at $\pt=10^{-3}$ and in 68\% and 86\% at $3\times10^{-3}$, compared with 41\% to 78\% for the remaining chains. Thus pSDRG helps most for the chains that the full circuit handles worst. These are chains in which the noise-free HVA is already inaccurate: all 20 Ising chains with the largest mitigated full-chain error at $D=4$ and $\pt=10^{-3}$ have a noise-free error above $10^{-3}$.

The coarser threshold $\rc=4$ removes more qubits, but at the lower noise level its error is too large. For the AT chain at $D=4$ and $\pt=10^{-3}$, its pSDRG error of order $10^{-3}$ dominates and the ratio drops below 1, so the reduced chain is the less accurate one. At $\pt=3\times10^{-3}$, where noise dominates, $\rc=4$ gives the largest gain for the AT chain at $D=4$. The best threshold therefore depends on the noise level. In this 12-qubit data set the median ratio at $\rc=8$ was never below 1.

\subsection{Dependence on chain size}
\label{sec:size}

\begin{figure*}[t]
\includegraphics[width=\textwidth]{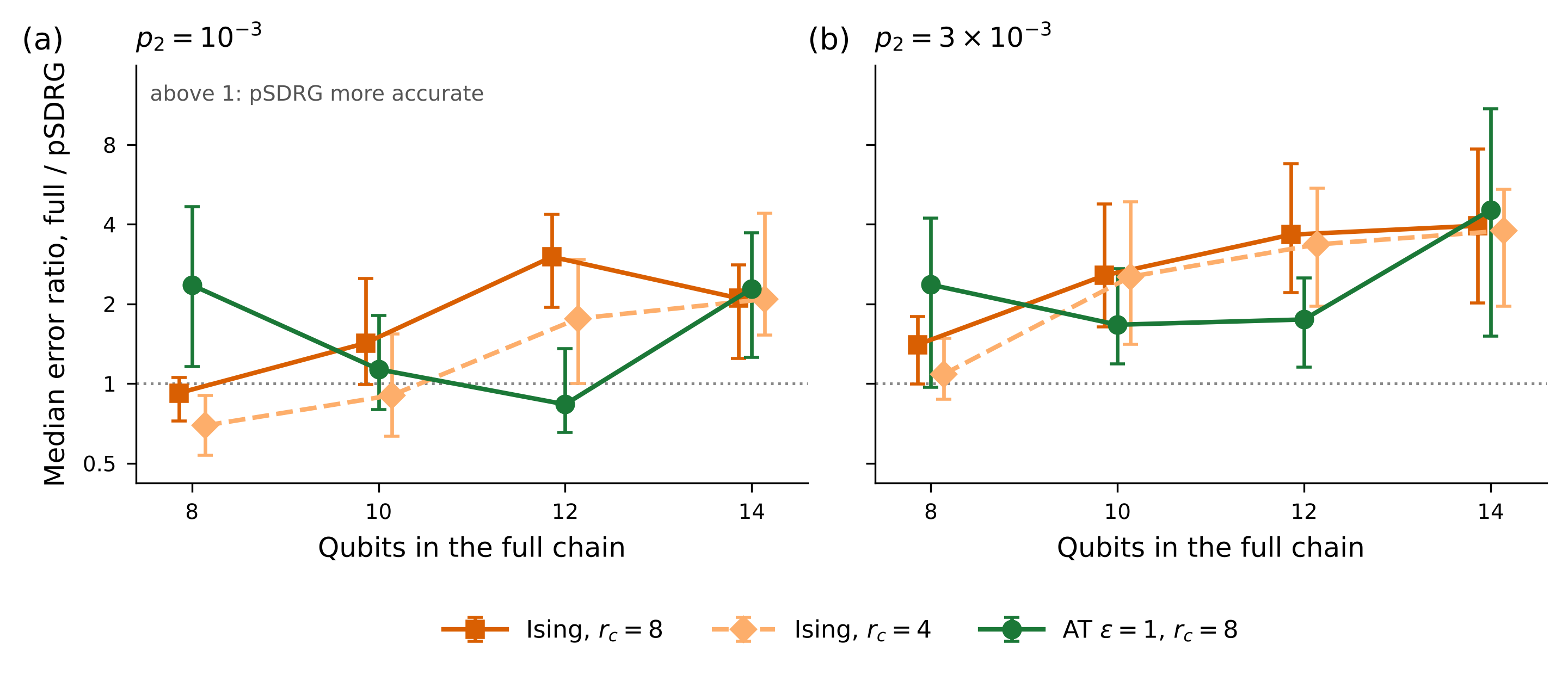}
\caption{Median per-chain error ratio full/pSDRG versus the number of qubits of the full chain, after symmetry verification and linear ZNE, at the depth $p\le3$ (Ising) or $p\le2$ (AT) with the smallest median error for each target; $D=4$; 100 chains per size (50 at 14 qubits), of which only the chains changed by pSDRG are used; bars are 95\% bootstrap intervals. (a) $\pt=10^{-3}$, (b) $\pt=3\times10^{-3}$. Values above 1 mean that pSDRG is more accurate.}
\label{fig:size}
\end{figure*}

\begin{table*}[t]
\caption{Size study at $D=4$ and $\rc=8$: median per-chain error ratio full/pSDRG after symmetry verification and linear ZNE, with its 95\% bootstrap interval in brackets, for the HVA on the Ising and AT chains (data of \figref{fig:size}) and for the SDRG-informed circuit of Sec.~\ref{sec:rga} on the same Ising chains. Chains: number of chains changed by pSDRG, out of 100 (50 at 14 qubits); only these are used. For each circuit, size, and target the depth or the number of repetitions with the smallest median error is taken.}
\label{tab:size}
\begin{ruledtabular}
\begin{tabular}{lcccccc}
 & & \multicolumn{3}{c}{Ising chain} & \multicolumn{2}{c}{AT chain}\\
$\pt$ & Qubits & Chains & HVA & SDRG-informed & Chains & HVA\\
\hline
$10^{-3}$ & 8 & 89 & 0.92 [0.72, 1.06] & 0.92 [0.77, 1.07] & 85 & 2.4 [1.16, 4.67]\\
 & 10 & 94 & 1.42 [0.99, 2.50] & 1.07 [0.93, 1.47] & 90 & 1.13 [0.80, 1.81]\\
 & 12 & 93 & 3.0 [1.95, 4.36] & 1.44 [1.10, 2.00] & 92 & 0.83 [0.65, 1.35]\\
 & 14 & 48 & 2.1 [1.24, 2.81] & 1.69 [1.09, 2.79] & 47 & 2.3 [1.25, 3.72]\\
$3\times10^{-3}$ & 8 & 89 & 1.40 [1.00, 1.79] & 0.99 [0.91, 1.05] & 85 & 2.4 [0.97, 4.22]\\
 & 10 & 94 & 2.6 [1.64, 4.77] & 0.99 [0.92, 1.17] & 90 & 1.67 [1.19, 2.72]\\
 & 12 & 93 & 3.7 [2.21, 6.77] & 1.12 [0.97, 2.13] & 92 & 1.75 [1.15, 2.50]\\
 & 14 & 48 & 4.0 [2.02, 7.69] & 1.34 [1.05, 2.50] & 47 & 4.5 [1.51, 10.9]\\
\end{tabular}
\end{ruledtabular}
\end{table*}

A separate data set tests how the comparison changes with the size of the full chain, from 8 to 14 qubits at $D=4$ (\figref{fig:size} and Table~\ref{tab:size}). For the Ising chain at $\rc=8$ the median ratio rises with size: from 1.4 at 8 qubits to 4.0 at 14 qubits at $\pt=3\times10^{-3}$, and from 0.92 to 2.1 at $\pt=10^{-3}$, with the largest value at 12 qubits. At 8 qubits and $\pt=10^{-3}$ the median ratio is below 1, with an interval that includes 1. The 95\% interval lies above 1 from 12 qubits on at $\pt=10^{-3}$ and from 10 qubits on at $\pt=3\times10^{-3}$ (at 8 qubits its lower bound is 0.996); the advantage is therefore resolved only for the larger chains. For the AT chain the trend is not resolved: the ratio is not monotonic in size, and its intervals are wide.

The 90th percentile does not improve in every case of this data set. For the Ising chain at 14 qubits and $\pt=10^{-3}$ it is $6.8\times10^{-3}$ for the $\rc=8$ chains against $5.0\times10^{-3}$ for the full ones (48 chains), and for the AT chain at 10 qubits and $\pt=10^{-3}$ it is $5.9\times10^{-3}$ against $2.6\times10^{-3}$ (90 chains). With 50 to 100 chains per point, a 90th percentile rests on five to ten chains. We conclude that the advantage of the reduced Ising chains grows from 8 to 14 qubits; whether this continues at larger sizes, and whether it holds for the AT chain, is open. Section~\ref{sec:rga} repeats this test with a second circuit.

\subsection{Training with finite shots}
\label{sec:train}

\begin{figure*}[t]
\includegraphics[width=0.85\textwidth]{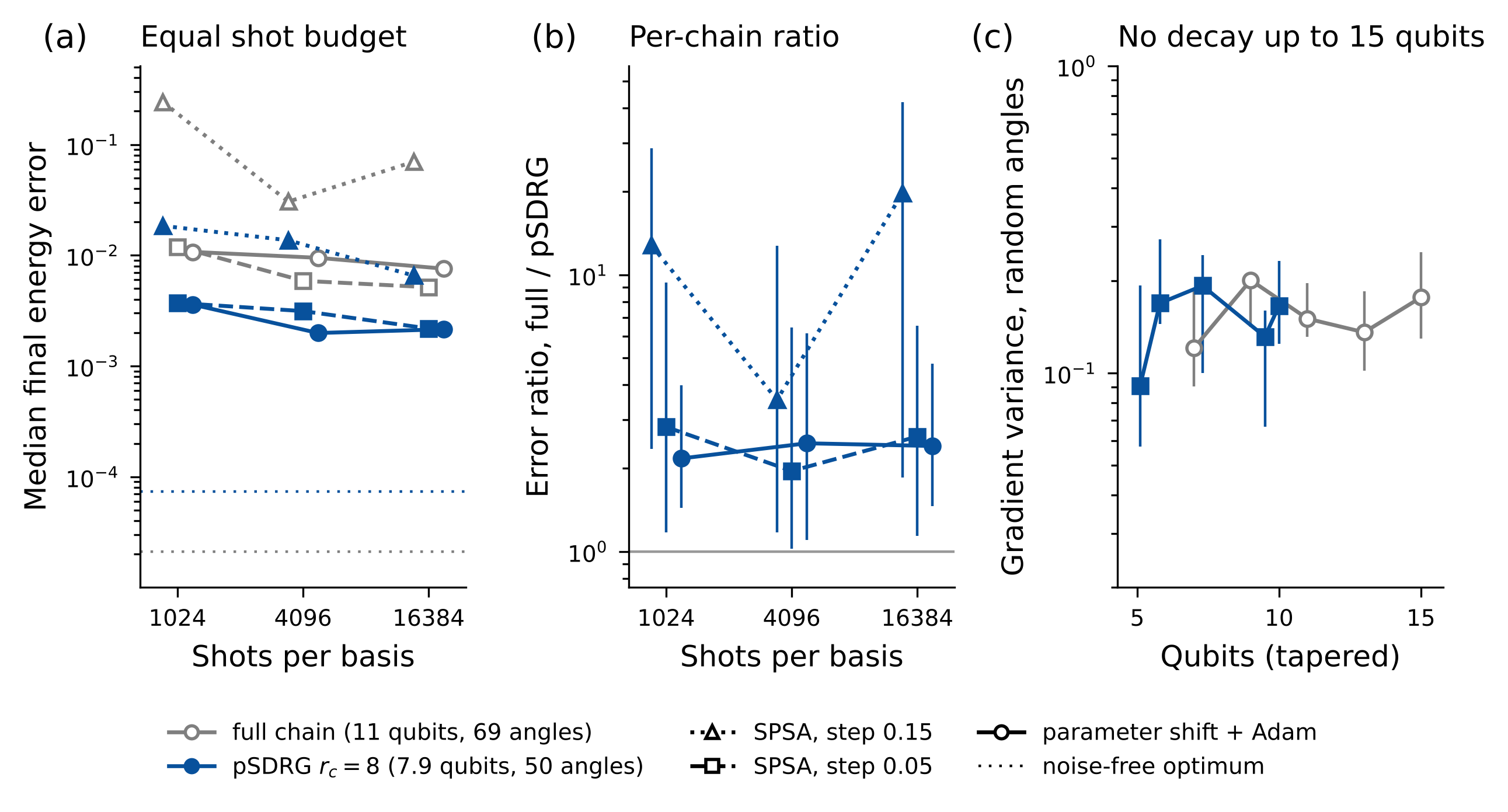}
\caption{Finite-shot training of 12-site Ising chains, $D=4$, $p=3$, 20 chains, full chain versus pSDRG with $\rc=8$. (a) Median final energy error versus the number of shots per measurement basis for three optimizers at equal total shot budget; dotted lines: median errors of the noise-free optima. (b) Median per-chain error ratio full/pSDRG with 95\% bootstrap intervals. (c) Variance of the energy gradient at uniformly random angles versus the number of qubits of the circuit (median and interquartile range over 10 chains per size, chains of 8 to 16 sites).}
\label{fig:train}
\end{figure*}

The results above use angles optimized without shot noise. As a first test of whether the reduced chains are also easier to train with sampled energies, we optimized 20 Ising chains of 12 sites ($D=4$, $p=3$, $\rc=8$) without gate noise, with energies estimated from bitstrings sampled in the $Z$ and $X$ bases (1024, 4096, or 16\,384 shots per basis). In the tapered sector the full chain has 11 qubits and 69 angles, and the reduced chain has 7.9 qubits and 50 angles on average. Both start from the same linear-ramp angles. We used three optimizers with the same total shot budget: simultaneous perturbation stochastic approximation (SPSA)~\cite{Spall1992} with a larger and a smaller first step, and parameter-shift gradients~\cite{Mitarai2018,Schuld2019} with the Adam optimizer~\cite{Kingma2014}. Appendix~\ref{app:numerics} gives the shot budgets and the optimizer settings.

With SPSA at the smaller step and with Adam, the reduced chains end at a smaller error (\figref{fig:train}). The median per-chain ratio is 2.0 to 2.8 for SPSA and 2.2 to 2.5 for Adam, all 95\% intervals lie above 1 (the lowest lower bound is 1.03), and the reduced chain is more accurate in 70\% to 90\% of the 20 chains. The final median errors are 0.005 to 0.012 for the full chain and 0.002 to 0.004 for the reduced one. With the larger SPSA step the full chain becomes unstable, ending worse than it started in 25\% to 35\% of the runs, and the ratio rises to 3.5 to 20; we regard this as an optimizer artifact and do not count it as an advantage of pSDRG. Both chains level off far above their noise-free optima (median errors $2.1\times10^{-5}$ and $7.3\times10^{-5}$), so with these shot budgets the angles are better optimized in simulation.

The variance of the energy gradient at random angles has a median between 0.09 and 0.20 for both chains of 8 to 16 sites [\figref{fig:train}(c)]. We see no decay with size in this range, which is too small to draw a conclusion about barren plateaus~\cite{McClean2018,Larocca2025}. The training difference between the two chains is in any case not caused by a difference in gradient variance.

\subsection{Comparison with a circuit designed from the SDRG}
\label{sec:rga}

\begin{table*}[t]
\caption{Two circuits on the same 12-site Ising chains (200 chains for each $D$; exact density matrices): the multi-angle HVA of Sec.~\ref{sec:vqe} and the SDRG-informed circuit described in the text, each on the full chain and on the chain left by pSDRG with $\rc=8$. Columns: depth $p$ (HVA) or number of repetitions $R$ (SDRG-informed) with the smallest median mitigated error; mean number of qubits and of angles; median number of CNOT gates after transpilation; median total error $\dmed$ of the noise-free circuit (ideal) and after symmetry verification and linear zero-noise extrapolation (SV+ZNE), and the 90th percentile $\dnin$ of the latter. Errors are in units of $10^{-3}$ and are total errors with respect to the full chain.}
\label{tab:rga}
\begin{ruledtabular}
\begin{tabular}{lllcccccccc}
 & & & & & & & & \multicolumn{2}{c}{$\dmed$ ($10^{-3}$)} & $\dnin$ ($10^{-3}$)\\
$D$ & $\pt$ & Circuit & Target & $p$ or $R$ & Qubits & Angles & CNOTs & ideal & SV+ZNE & SV+ZNE\\
\hline
4 & $10^{-3}$ & HVA & full & 3 & 12.0 & 69 & 64 & 0.026 & 0.20 & 4.6\\
 & & HVA & $\rc=8$ & 3 & 8.5 & 48 & 42 & 0.053 & 0.091 & 0.67\\
 & & SDRG-informed & full & 2 & 12.0 & 67 & 66.5 & 0.0023 & 0.13 & 0.59\\
 & & SDRG-informed & $\rc=8$ & 2 & 8.5 & 47 & 42 & 0.031 & 0.12 & 0.34\\
 & $3\times10^{-3}$ & HVA & full & 2 & 12.0 & 46 & 40 & 0.29 & 1.0 & 20\\
 & & HVA & $\rc=8$ & 2 & 8.5 & 32 & 26 & 0.10 & 0.27 & 4.1\\
 & & SDRG-informed & full & 1 & 12.0 & 34 & 36 & 0.18 & 0.53 & 3.0\\
 & & SDRG-informed & $\rc=8$ & 1 & 8.5 & 24 & 23 & 0.20 & 0.34 & 2.4\\
2 & $10^{-3}$ & HVA & full & 3 & 12.0 & 69 & 66 & 0.46 & 0.35 & 13\\
 & & HVA & $\rc=8$ & 3 & 10.5 & 60 & 60 & 0.20 & 0.25 & 11\\
 & & SDRG-informed & full & 2 & 12.0 & 69 & 75 & 0.050 & 0.22 & 0.98\\
 & & SDRG-informed & $\rc=8$ & 2 & 10.5 & 61 & 68 & 0.097 & 0.21 & 0.82\\
 & $3\times10^{-3}$ & HVA & full & 2 & 12.0 & 46 & 44 & 3.5 & 2.2 & 26\\
 & & HVA & $\rc=8$ & 2 & 10.5 & 40 & 40 & 1.6 & 1.3 & 21\\
 & & SDRG-informed & full & 1 & 12.0 & 35 & 39 & 2.9 & 1.8 & 10\\
 & & SDRG-informed & $\rc=8$ & 1 & 10.5 & 31 & 35 & 2.6 & 2.1 & 10\\
\end{tabular}
\end{ruledtabular}
\end{table*}

All comparisons above use one family of circuits. To test how far they depend on it, we repeated the 12-qubit Ising study with a second circuit, which is built from the SDRG of the chain and keeps one qubit per spin. It is our adaptation to the open chain of the construction that Joch and Fauseweh introduced for the two-dimensional random transverse-field Ising model~\cite{JochFauseweh2026}. The full SDRG of the chain to be simulated, which is either the full chain or the chain left by pSDRG, groups its sites into clusters (7 on average for the 12-site chains). The initial state is the SDRG ground state, a product of one Greenberger--Horne--Zeilinger state per cluster, prepared with one Hadamard gate and a sequence of CNOT gates in each cluster. Each of $R$ repetitions of the variational part then applies $ZZ$ rotations on the bonds selected by the matching rule of Ref.~\cite{JochFauseweh2026}, $X$ rotations on all qubits, $ZZ$ rotations between successive sites of each cluster, and $X$ rotations on the sites of the clusters with more than one site, every gate with its own angle. The circuit conserves the parity, so that symmetry verification applies unchanged. In 39\% ($D=4$) and 52\% ($D=2$) of the full chains at least one cluster is not contiguous; the SWAP gates that this requires on a line are included in the CNOT counts. Optimization, transpilation, noise model, and mitigation are those of the HVA circuits, and the chains are the same 200 realizations for each $D$ (Appendix~\ref{app:numerics}). We ran $R=0$, 1, and 2 and report, as for the HVA, the $R$ with the smallest median mitigated error. The adaptation to one dimension and the parameters of the matching rule are our choices, so the numbers below characterize our implementation and are not a benchmark of Ref.~\cite{JochFauseweh2026}.

The SDRG state alone ($R=0$) has a median error of $7.4\times10^{-2}$ at $D=4$ and 0.13 at $D=2$. This is larger than the error of the full-SDRG energy on the same chains ($1.4\times10^{-2}$ and $4.4\times10^{-2}$), which contains the second-order energy shifts, so the accuracy of the circuit comes from its variational gates.

\begin{table*}[t]
\caption{Paired comparisons for the two circuits on the 12-site Ising chains of Table~\ref{tab:rga}, after symmetry verification and linear ZNE. Each row compares a first with a second estimate. Ratio: median over chains of the per-chain error ratio first/second, with its 95\% bootstrap interval in brackets. Second better: share of chains in which the second estimate is more accurate. $\dnin$: 90th-percentile error of the first $\to$ second estimate, in units of $10^{-3}$. Chains: number of chains used; the comparison full/reduced uses only the chains that pSDRG changes. Reduced: chain left by pSDRG with $\rc=8$. The comparison full/reduced for the HVA is in Table~\ref{tab:noise}.}
\label{tab:rgapair}
\begin{ruledtabular}
\begin{tabular}{lllcccc}
Comparison (first/second) & $D$ & $\pt$ & Chains & Ratio & Second better & $\dnin$ ($10^{-3}$)\\
\hline
Full chain: HVA/SDRG-informed & 4 & $10^{-3}$ & 200 & 2.0 [1.42, 2.87] & 64\% & 4.6 $\to$ 0.59\\
 &  & $3\times10^{-3}$ & 200 & 3.0 [2.21, 4.13] & 71\% & 20 $\to$ 3.0\\
 & 2 & $10^{-3}$ & 200 & 3.6 [2.55, 4.94] & 74\% & 13 $\to$ 0.98\\
 &  & $3\times10^{-3}$ & 200 & 1.74 [1.02, 2.92] & 57\% & 26 $\to$ 10\\
Reduced chain: HVA/SDRG-informed & 4 & $10^{-3}$ & 200 & 0.74 [0.63, 1.06] & 45\% & 0.67 $\to$ 0.34\\
 &  & $3\times10^{-3}$ & 200 & 0.85 [0.60, 1.16] & 47\% & 4.1 $\to$ 2.4\\
 & 2 & $10^{-3}$ & 200 & 1.97 [1.55, 3.42] & 64\% & 11 $\to$ 0.82\\
 &  & $3\times10^{-3}$ & 200 & 0.95 [0.70, 1.59] & 49\% & 21 $\to$ 10\\
SDRG-informed: full/reduced & 4 & $10^{-3}$ & 193 & 1.15 [1.03, 1.41] & 58\% & 0.59 $\to$ 0.34\\
 &  & $3\times10^{-3}$ & 193 & 1.17 [0.97, 1.59] & 54\% & 3.1 $\to$ 2.5\\
 & 2 & $10^{-3}$ & 143 & 1.15 [1.00, 1.37] & 58\% & 0.80 $\to$ 0.63\\
 &  & $3\times10^{-3}$ & 143 & 0.94 [0.91, 0.96] & 28\% & 8.7 $\to$ 8.7\\
Full SDRG-informed/reduced HVA & 4 & $10^{-3}$ & 200 & 1.27 [0.95, 1.71] & 56\% & 0.59 $\to$ 0.67\\
 &  & $3\times10^{-3}$ & 200 & 1.92 [1.21, 2.78] & 62\% & 3.0 $\to$ 4.1\\
 & 2 & $10^{-3}$ & 200 & 0.49 [0.28, 0.79] & 38\% & 0.98 $\to$ 11\\
 &  & $3\times10^{-3}$ & 200 & 1.07 [0.59, 1.45] & 52\% & 10 $\to$ 21\\
\end{tabular}
\end{ruledtabular}
\end{table*}

On the full chain the SDRG-informed circuit is the more accurate of the two at a comparable cost (Tables~\ref{tab:rga} and \ref{tab:rgapair}). At $D=4$ and $\pt=10^{-3}$ its best version, $R=2$, has nearly the same numbers of angles and CNOT gates as the HVA at $p=3$ and nearly the same depth after transpilation (67 against 63), a mitigated median error 1.5 times smaller, and a 90th percentile 7.9 times smaller. Over the two disorder strengths and the two noise strengths, the median per-chain ratio of the HVA error to the error of the SDRG-informed circuit is 1.7 to 3.6, with all 95\% intervals above 1, and the SDRG-informed circuit is more accurate in 57\% to 74\% of the chains. The 90th percentile is lower by a factor of 2.6 to 14. The difference is already there without noise: the noise-free 90th percentile of the full chain at $D=4$ is $5.9\times10^{-5}$ for $R=2$ and $4.7\times10^{-3}$ for the HVA at $p=3$. At $\pt=10^{-3}$ the share of full chains that reach a total error of $10^{-3}$ rises from 80\% to 96.5\% at $D=4$ and from 57.5\% to 92.5\% at $D=2$.

With the SDRG-informed circuit the gain from pSDRG is mainly a gain in cost. At $D=4$ the reduced chains have 8.5 instead of 12 qubits and need more than a third fewer CNOT gates (Table~\ref{tab:rga}). On the chains that pSDRG changes, the median per-chain ratio of the full-chain error to the reduced-chain error is 1.15 at $\pt=10^{-3}$, with an interval above 1, and 1.17 at $3\times10^{-3}$, with an interval that includes 1 (Table~\ref{tab:rgapair}). With the HVA the corresponding ratios are 1.99 and 3.1 (Table~\ref{tab:noise}). At $D=2$, where pSDRG leaves 10.5 qubits on average and saves about 10\% of the CNOT gates, there is no significant gain in accuracy, and at $\pt=3\times10^{-3}$ the full chain is the slightly more accurate one in 72\% of the changed chains.

Two further comparisons put these numbers in context (lower half of Table~\ref{tab:rgapair}). First, pSDRG followed by the HVA and the SDRG-informed circuit on the full chain are two ways of using the SDRG, and neither is better throughout. At $D=4$ pSDRG with the HVA has the smaller median error, significantly so only at $\pt=3\times10^{-3}$, a similar 90th percentile, and about a third fewer CNOT gates (42 and 26 against 66.5 and 36). At $D=2$ and $\pt=10^{-3}$ the SDRG-informed circuit on the full chain is the better one: its median error is half as large and its 90th percentile is smaller by a factor of 11. Second, on the reduced chains at $D=4$ the two circuits have indistinguishable medians, and the SDRG-informed circuit has the smaller 90th percentile. The combination of pSDRG with the SDRG-informed circuit gives the smallest 90th percentile of Table~\ref{tab:rga} at $D=4$ and $\pt=10^{-3}$, $3.4\times10^{-4}$, with 99\% of the chains below a total error of $10^{-3}$.

\begin{figure*}[t]
\includegraphics[width=0.95\textwidth]{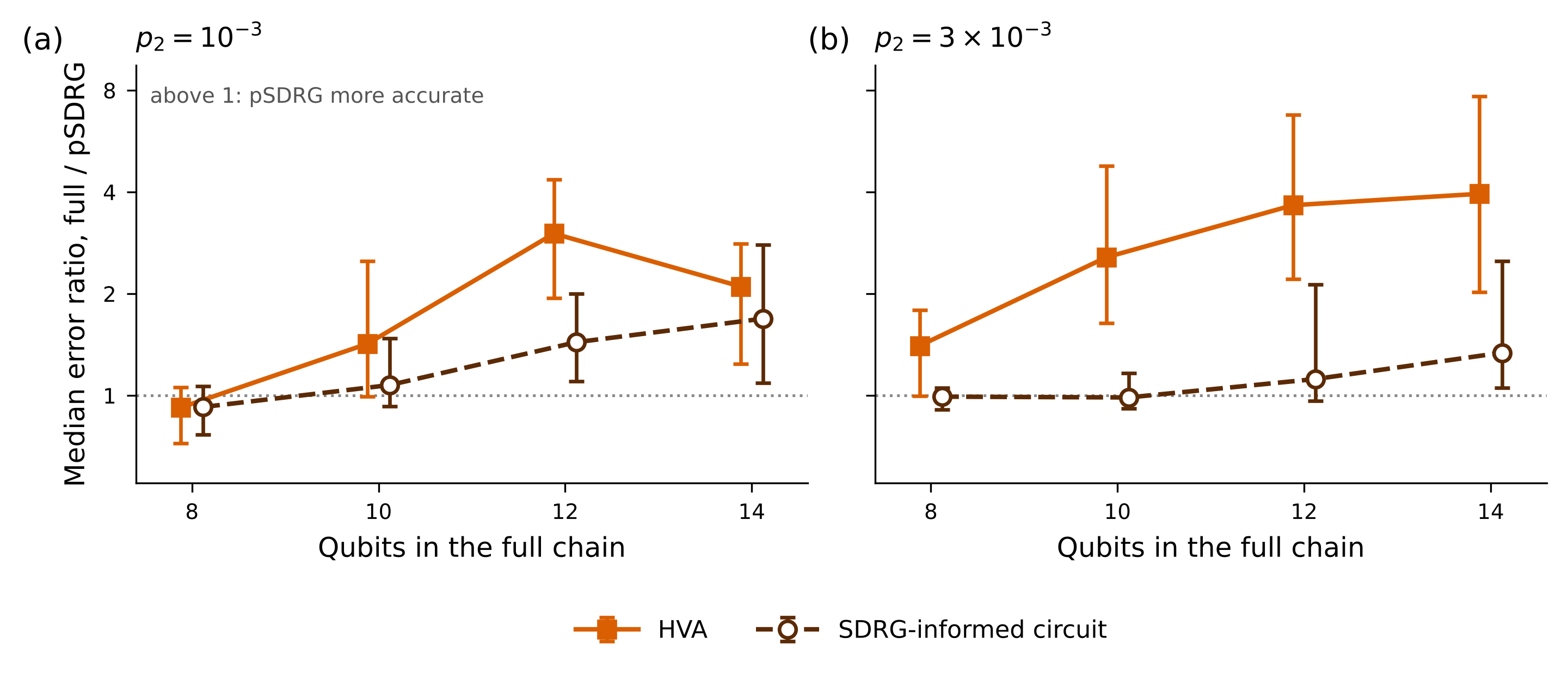}
\caption{Size dependence for two circuits. Median per-chain error ratio full/pSDRG ($\rc=8$) versus the number of qubits of the full Ising chain, after symmetry verification and linear ZNE, for the HVA (data of \figref{fig:size}) and for the SDRG-informed circuit on the same chains; $D=4$; 100 chains per size (50 at 14 qubits), of which the chains changed by pSDRG are used; for each circuit, size, and target the depth $p\le3$ or the number of repetitions $R\le2$ with the smallest median error; bars are 95\% bootstrap intervals. (a) $\pt=10^{-3}$, (b) $\pt=3\times10^{-3}$.}
\label{fig:sizerga}
\end{figure*}

\begin{table*}[t]
\caption{Size study of the Ising chain with the SDRG-informed circuit ($D=4$, $\rc=8$), after symmetry verification and linear ZNE. Upper part, paired statistics. CNOTs: median number of CNOT gates for the full and for the reduced chain. $\dnin$: 90th-percentile error of the full and of the reduced chain in units of $10^{-3}$. Reduced better: share of chains in which the reduced chain is more accurate. These three entries use the chains changed by pSDRG (Table~\ref{tab:size}). HVA/SDRG-informed: median per-chain ratio of the HVA error to the error of the SDRG-informed circuit over all chains, with its 95\% bootstrap interval, on the full and on the reduced chain. Lower part: median $\dmed$ and 90th percentile $\dnin$ over all chains (100 per size, 50 at 14 qubits) in units of $10^{-3}$, for the four combinations of circuit and target.}
\label{tab:size2}
\begin{ruledtabular}
\begin{tabular}{lcccccccc}
 & & \multicolumn{2}{c}{CNOTs} & \multicolumn{2}{c}{$\dnin$ ($10^{-3}$)} & Reduced & \multicolumn{2}{c}{HVA/SDRG-informed}\\
$\pt$ & Qubits & full & reduced & full & reduced & better & full chain & reduced chain\\
\hline
$10^{-3}$ & 8 & 39 & 24 & 0.39 & 0.37 & 46\% & 0.74 [0.52, 1.03] & 0.67 [0.58, 0.92]\\
 & 10 & 56 & 39 & 0.40 & 0.30 & 52\% & 1.21 [0.66, 1.80] & 0.80 [0.66, 0.98]\\
 & 12 & 69 & 49 & 0.55 & 0.32 & 60\% & 2.2 [1.40, 3.54] & 1.07 [0.80, 1.32]\\
 & 14 & 89 & 55 & 1.1 & 0.52 & 65\% & 3.1 [1.54, 4.96] & 1.69 [1.16, 3.95]\\
$3\times10^{-3}$ & 8 & 21 & 14 & 2.7 & 2.8 & 48\% & 0.82 [0.43, 1.61] & 0.61 [0.37, 0.81]\\
 & 10 & 30.5 & 21 & 2.9 & 3.1 & 47\% & 2.3 [1.22, 3.19] & 0.76 [0.49, 1.06]\\
 & 12 & 37 & 24 & 3.1 & 3.0 & 55\% & 3.8 [1.61, 5.72] & 0.85 [0.52, 1.56]\\
 & 14 & 46.5 & 29 & 3.3 & 2.8 & 67\% & 2.7 [2.21, 4.96] & 1.11 [0.72, 2.51]\\
\end{tabular}
\end{ruledtabular}
\vspace{1ex}
\begin{ruledtabular}
\begin{tabular}{lccccccccc}
 & & \multicolumn{2}{c}{HVA, full} & \multicolumn{2}{c}{HVA, reduced} & \multicolumn{2}{c}{SDRG-informed, full} & \multicolumn{2}{c}{SDRG-informed, reduced}\\
$\pt$ & Qubits & $\dmed$ & $\dnin$ & $\dmed$ & $\dnin$ & $\dmed$ & $\dnin$ & $\dmed$ & $\dnin$\\
\hline
$10^{-3}$ & 8 & 0.12 & 2.1 & 0.11 & 0.41 & 0.18 & 0.38 & 0.17 & 0.37\\
 & 10 & 0.11 & 3.9 & 0.090 & 0.50 & 0.16 & 0.42 & 0.13 & 0.31\\
 & 12 & 0.21 & 7.3 & 0.091 & 0.74 & 0.14 & 0.53 & 0.11 & 0.34\\
 & 14 & 0.36 & 6.1 & 0.16 & 7.1 & 0.39 & 1.1 & 0.15 & 0.55\\
$3\times10^{-3}$ & 8 & 0.33 & 3.8 & 0.19 & 0.85 & 0.40 & 2.9 & 0.38 & 2.8\\
 & 10 & 0.72 & 18 & 0.23 & 7.2 & 0.43 & 2.9 & 0.37 & 3.2\\
 & 12 & 1.1 & 17 & 0.32 & 3.0 & 0.68 & 3.1 & 0.32 & 3.0\\
 & 14 & 1.4 & 18 & 0.58 & 6.0 & 0.90 & 3.2 & 0.46 & 2.8\\
\end{tabular}
\end{ruledtabular}
\end{table*}

We also repeated the size study of Sec.~\ref{sec:size} with the SDRG-informed circuit on the same Ising chains, with $R=1$ and 2 (\figref{fig:sizerga} and Tables~\ref{tab:size} and \ref{tab:size2}). The ratio of the full-chain error to the reduced-chain error again rises with the size of the full chain, but it stays below that of the HVA. At $\pt=10^{-3}$ its 95\% interval lies above 1 at 12 and 14 qubits; at $\pt=3\times10^{-3}$ it does so only at 14 qubits. The 90th percentile follows the same trend at $\pt=10^{-3}$: between 8 and 14 qubits it grows by a factor of about 3 for the full chains and of 1.4 for the reduced ones. At $\pt=3\times10^{-3}$ the two 90th percentiles agree within 20\% at every size. The reduced chains need 29\% to 38\% fewer CNOT gates at $R=2$. On the full chain the advantage of the SDRG-informed circuit over the HVA grows with size as well: at $\pt=10^{-3}$ the two circuits do not differ significantly at 8 and 10 qubits, and the HVA error is two to three times larger at 12 and 14 qubits. At 14 qubits and $\pt=10^{-3}$ the reduced chain with the SDRG-informed circuit is the most accurate of the four combinations, in the median and in the 90th percentile (lower part of Table~\ref{tab:size2}). The 12-qubit ratio of 1.44 was obtained on 100 chains that differ from the 200 chains of Table~\ref{tab:rga}, where the ratio is 1.15; the two intervals overlap. For both circuits, then, the gain from pSDRG grows from 8 to 14 qubits, and it is smaller for the circuit that follows the SDRG clusters.

These results qualify the comparisons of Secs.~\ref{sec:ladder} to \ref{sec:size}. For the Ising chain, the large gains of pSDRG with the HVA come mostly from chains that the HVA at a fixed depth does not represent well on the full chain. A circuit that follows the SDRG clusters removes this weakness without removing qubits. What pSDRG adds to such a circuit at strong disorder is a smaller problem, with 29\% fewer qubits and more than a third fewer CNOT gates, at an equal or slightly smaller error. The comparison is limited to Ising chains of 8 to 14 qubits. We did not build an SDRG-informed circuit for the AT chain, and the finite-shot training was not repeated with this circuit.

\subsection{Comparison with a hardware-efficient circuit}
\label{sec:hea}

\begin{table*}[t]
\caption{Hardware-efficient circuit on the 12-qubit chains of Table~\ref{tab:ladder} ($D=4$, 200 chains per row, exact density matrices), optimized for the energy alone (free) or with a penalty that keeps the state in the parity sector of the ground state (penalty). The number of layers is matched to the CNOT count of the HVA circuit of the same chain at depth $p\le4$ (Ising) or $p\le2$ (AT); shown is the match with the smallest median mitigated error, and the column HVA $p$ gives the HVA depth to which its layers are matched. This depth can differ from that of the HVA row in Table~\ref{tab:ladder} with which it is compared, because each circuit is shown at its own best depth: for the AT chain with $\rc=8$ at $\pt=3\times10^{-3}$, for instance, the free variant is best with its layers matched to $p=2$ (73.5 CNOT gates) and the HVA at $p=1$ (34 CNOT gates). Columns: median number of layers, mean number of angles, median number of CNOT gates and median depth after transpilation; median total error $\dmed$ of the noise-free circuit (ideal) and after symmetry verification and linear zero-noise extrapolation (SV+ZNE), and the 90th percentile $\dnin$ of the latter. Errors are in units of $10^{-3}$. The corresponding HVA rows are in Table~\ref{tab:ladder}.}
\label{tab:hea}
\begin{ruledtabular}
\begin{tabular}{lllcccccccc}
 & & & & & & & & \multicolumn{2}{c}{$\dmed$ ($10^{-3}$)} & $\dnin$ ($10^{-3}$)\\
Model & $\pt$ & Variant, target & HVA $p$ & Layers & Angles & CNOTs & Depth & ideal & SV+ZNE & SV+ZNE\\
\hline
Ising & $10^{-3}$ & free, full & 1 & 2 & 34 & 22 & 16 & 0.19 & 1.4 & 3.7\\
 & & free, $\rc=8$ & 1 & 2 & 25 & 15 & 16 & 0.12 & 0.78 & 3.5\\
 & & penalty, full & 4 & 8 & 105 & 88 & 52 & 0.68 & 2.4 & 9.9\\
 & & penalty, $\rc=8$ & 3 & 6 & 55 & 42 & 40 & 0.27 & 1.2 & 8.4\\
 & $3\times10^{-3}$ & free, full & 1 & 2 & 34 & 22 & 16 & 0.19 & 4.1 & 6.6\\
 & & free, $\rc=8$ & 1 & 2 & 25 & 15 & 16 & 0.12 & 2.4 & 5.4\\
 & & penalty, full & 4 & 8 & 105 & 88 & 52 & 0.68 & 4.4 & 14\\
 & & penalty, $\rc=8$ & 3 & 6 & 55 & 42 & 40 & 0.27 & 2.9 & 10\\
AT & $10^{-3}$ & free, full & 1 & 6 & 85 & 66 & 42 & 0.23 & 5.7 & 10\\
 & & free, $\rc=8$ & 1 & 5 & 48 & 35 & 36 & 0.19 & 1.7 & 6.9\\
 & & penalty, full & 2 & 14 & 172 & 154 & 88.5 & 2.7 & 3.3 & 21\\
 & & penalty, $\rc=8$ & 2 & 14 & 97 & 73.5 & 88 & 0.30 & 0.94 & 7.3\\
 & $3\times10^{-3}$ & free, full & 1 & 6 & 85 & 66 & 42 & 0.23 & 23 & 37\\
 & & free, $\rc=8$ & 2 & 14 & 97 & 73.5 & 88 & 0.091 & 3.6 & 76\\
 & & penalty, full & 2 & 14 & 172 & 154 & 88.5 & 2.7 & 8.8 & 23\\
 & & penalty, $\rc=8$ & 2 & 14 & 97 & 73.5 & 88 & 0.30 & 1.2 & 9.7\\
\end{tabular}
\end{ruledtabular}
\end{table*}

The third circuit uses no information about the Hamiltonian. The hardware-efficient circuit~\cite{Kandala2017} starts from $|0\rangle^{\otimes n}$, applies a rotation $R_y$ to every qubit, and then $d$ layers, each a brick-wall layer of CNOT gates between neighboring qubits of the line followed by $R_y$ rotations on all qubits; it has $n(d+1)$ angles for $n$ qubits. For every chain, every target, and every HVA depth $p$, we chose $d$ such that the number of CNOT gates is closest to that of the transpiled HVA circuit of that chain. Because the brick-wall pattern is native to a line of qubits, its depth at equal CNOT count is smaller than that of the HVA, for instance 52 against 74 for the full Ising chain at $p=4$ and 88.5 against 186 for the full AT chain at $p=2$. The circuit does not conserve the parities, and we used two variants. The free variant is optimized for the energy alone. The second variant is optimized with the cost $\langle H\rangle+2\Omega\,(1-\langle\Pi\rangle)$, where $\Omega$ is the largest coupling of the chain, a penalty that keeps the state in the sector on which symmetry verification projects. Both were optimized without noise from six starting points, one of them the initial state of the HVA, on the same 200 chains per model and $D$ as before, for the full chain and for $\rc=8$, with the same transpilation, noise model, and mitigation.

Without noise the free variant is a good ansatz (column ``ideal'' of Table~\ref{tab:hea}). On the full Ising chain at $D=4$ its median error with 22 CNOT gates is far below that of the HVA at $p=1$ with 18 ($9.3\times10^{-3}$), and at larger depth it equals that of the HVA ($2.4\times10^{-5}$ with 66 CNOT gates against $2.6\times10^{-5}$ with 64). At that depth its 90th percentile is $5.9\times10^{-4}$, against $4.7\times10^{-3}$ for the HVA. It reaches these energies in states that break the parity symmetry: its median parity weight $\langle\Pi\rangle$ is 0.50 for the Ising chain and 0.25 for the AT chain, which costs almost no energy because the parity sectors are nearly degenerate in these chains. The variant with the penalty stays in the sector, with a median parity weight of 0.89 to 0.99 at $\pt=10^{-3}$, but is much less accurate without noise (Table~\ref{tab:hea}).

\begin{table}[t]
\caption{Median per-chain error ratios for the hardware-efficient circuit (HEA) on the 12-qubit chains, after symmetry verification and linear ZNE; 200 chains per model and $D$. Columns 4 to 7: error of the HEA divided by the error of the HVA on the same chain, for the free and the penalty variant, on the full chain and on the chain reduced with $\rc=8$ (red.). Last two columns: full-chain error divided by reduced-chain error for the HEA, on the chains that pSDRG changes (pen.: penalty variant). Each circuit enters at the depth with its smallest median mitigated error, the HEA as in Table~\ref{tab:hea} and the HVA as in Table~\ref{tab:ladder} (at $D=2$ at its own best depth), so the two circuits of a ratio can differ in their CNOT count; the comparison at equal CNOT count is given in the text.}
\label{tab:heapair}
\begin{ruledtabular}
\begin{tabular}{lllcccccc}
 & & & \multicolumn{4}{c}{HEA/HVA} & \multicolumn{2}{c}{full/red.}\\
 & & & \multicolumn{2}{c}{free} & \multicolumn{2}{c}{penalty} & free & pen.\\
Model & $D$ & $\pt$ & full & red. & full & red. & & \\
\hline
Ising & 4 & $10^{-3}$ & 6.8 & 6.7 & 9.1 & 12 & 1.96 & 1.71\\
 &  & $3\times10^{-3}$ & 3.5 & 8.4 & 2.5 & 9.4 & 1.74 & 1.39\\
 & 2 & $10^{-3}$ & 5.7 & 7.4 & 6.0 & 8.6 & 1.35 & 1.37\\
 &  & $3\times10^{-3}$ & 2.5 & 3.1 & 2.2 & 3.6 & 1.22 & 1.08\footnotemark[1]\\
AT & 4 & $10^{-3}$ & 13 & 3.3 & 7.1 & 1.83 & 3.0 & 3.2\\
 &  & $3\times10^{-3}$ & 4.5 & 2.0 & 3.0 & 1.00\footnotemark[1] & 4.1 & 6.1\\
 & 2 & $10^{-3}$ & 14 & 6.5 & 7.9 & 5.0 & 1.62 & 2.1\\
 &  & $3\times10^{-3}$ & 2.5 & 4.8 & 1.20\footnotemark[1] & 1.35 & 1.56 & 4.5\\
\end{tabular}
\end{ruledtabular}
\footnotetext[1]{The 95\% bootstrap interval includes 1.}
\end{table}

With noise and mitigation the HVA is the more accurate circuit (Tables~\ref{tab:hea} and \ref{tab:heapair}). Over the two models, $D=2$ and 4, the two noise strengths, the two targets, and the two variants, the median per-chain ratio of the error of the hardware-efficient circuit to that of the HVA is between 1.4 and 14 in 30 of the 32 cases, with 95\% intervals above 1. In the two remaining cases, both for the AT chain with the penalty at $\pt=3\times10^{-3}$, the two circuits are indistinguishable (intervals 0.97 to 1.08 and 0.86 to 1.87). For the full chains at $D=4$ and $\pt=10^{-3}$ the mitigated median error of the hardware-efficient circuit is 7 to 14 times that of the HVA (Tables~\ref{tab:ladder} and \ref{tab:hea}).

These ratios compare each circuit at its own best depth. At equal CNOT count, we compare on each chain the hardware-efficient circuit with the HVA at the depth $p$ to which its layers were matched. Over the 96 combinations of model, $D$, noise strength, target, variant, and $p$, the HVA is more accurate in 81 (95\% interval above 1), and the two are indistinguishable in 7. The free variant is more accurate in the remaining 8, all for the Ising chain at the smallest depth, $p=1$ with 12 to 22 CNOT gates, by a factor of 1.6 to 8.7 in the median. This is also the depth at which the free variant is best (Table~\ref{tab:hea}); in these cases the HVA reaches a smaller error at its own best depth, with 1.7 to 3 times as many CNOT gates.

The free variant loses its noise-free accuracy for two reasons. First, symmetry verification removes little from a state that has weight in several parity sectors. Second, its mitigated error grows in proportion to the noise strength, from $1.4\times10^{-3}$ to $4.1\times10^{-3}$ for the full Ising chain, whereas that of the HVA at fixed depth $p=3$ grows by a factor of 13. A linear growth is expected for noise that the extrapolation does not remove: CNOT folding amplifies only the noise of the CNOT gates, and this circuit has 34 single-qubit rotations for 22 CNOT gates. For this circuit the extrapolation lowers the error by a factor of 5, against 35 for the HVA. The comparison of the two circuits therefore depends on the noise model and on the mitigation protocol, and a protocol that also amplifies the single-qubit noise could change it.

The hardware-efficient circuit also profits from pSDRG (last two columns of Table~\ref{tab:heapair}). On the chains that pSDRG changes, the median ratio of the full-chain error to the reduced-chain error at $D=4$ is 1.4 to 2.0 for the Ising chain and 3.0 to 6.1 for the AT chain. At $D=2$ it is 1.1 to 1.4 for the Ising chain and 1.6 to 4.5 for the AT chain. The 95\% interval lies above 1 in 15 of the 16 cases; the exception is the Ising chain at $D=2$ and $\pt=3\times10^{-3}$ with the penalty (interval 0.88 to 1.28).

The three circuits together give the following picture at the strongest disorder: pSDRG lowers the mitigated error of the reduced chains for the hardware-efficient circuit in both models, for the HVA in the Ising chain and, at the larger noise strength, in the AT chain, and only slightly for the SDRG-informed circuit. The gain in accuracy is smallest for the circuit that already follows the SDRG clusters. The saving in qubits is the same for all circuits, and all of them need fewer CNOT gates on the reduced chain.

At matched cost, the comparison of full and reduced chains does not depend on the choice of circuit. We pooled all depths and repetition numbers of the three circuits that were run on all 200 chains at $D=4$ and asked how many CNOT gates (median over chains) are needed to bring a given share of the chains below a total mitigated error of $10^{-3}$; the chains that pSDRG solves completely are included. At $\pt=10^{-3}$ half of the Ising chains reach this error with 36 CNOT gates on the full chain and with 15 on the chain reduced at $\rc=8$, and three quarters with 64 and 23. At $\pt=3\times10^{-3}$ the full Ising chain reaches at most 70\% at any of the costs studied, whereas the reduced chain reaches 75\% with 23 CNOT gates. For the AT chain half of the chains reach $10^{-3}$ with 152 CNOT gates on the full chain and 34 on the reduced chain at $\pt=10^{-3}$; at $\pt=3\times10^{-3}$ at most 28\% of the full chains and 50\% of the reduced chains reach it.

\section{Discussion}
\label{sec:discussion}

\textit{Scope.} The method is useful only where the local energy scales are broadly distributed. At $D=1$ few terms reach $r\ge\rc$, and pSDRG removes a few percent of the qubits at most. This does not make the method unreliable there, because the control ratios are computed from the couplings of the realization and the user knows before any quantum computation how many qubits will be removed. Because pSDRG performs only the well-separated decimations early in the flow, the fraction it removes is set by the bare distribution of the couplings and does not grow with chain length. The saving is a constant fraction, about 30\% of the qubits at $\dnin=10^{-4}$ and the strongest disorder, or about 50\% with the correction of Sec.~\ref{sec:estimate} (Table~\ref{tab:saved}), and the remaining chain is still critical. The asymptotic exactness of SDRG at the infinite-randomness fixed point is therefore not what makes the method work. A threshold that depends on the stage of the flow could remove a growing fraction in longer chains; we have not tested this.

Our error model is statistical. The pSDRG energy is not variational, the sign of its error is fixed in the Ising chain and mixed in the AT chain, and our statements concern percentiles over disorder realizations, not bounds for an individual realization. In both models the error of an individual realization can nevertheless be predicted and largely removed (Sec.~\ref{sec:estimate}); the prediction is sharper for the Ising chain, where the error has a fixed sign.

\textit{What was not compared.} Two of our comparisons are incomplete, and one is missing. The comparison with a hardware-efficient circuit (Sec.~\ref{sec:hea}) holds for our noise model and mitigation protocol, in which CNOT folding does not amplify single-qubit noise; without noise the free hardware-efficient circuit is as accurate as the HVA. The comparison with the SDRG-informed circuit (Sec.~\ref{sec:rga}) covers only Ising chains of 8 to 14 qubits and uses our own adaptation of the construction of Ref.~\cite{JochFauseweh2026}; the circuits of Refs.~\cite{Joch2025,Joch2026} were not tested, and no such circuit was built for the AT chain, for which the gains of pSDRG under noise therefore rest on the HVA alone. Those circuits and pSDRG use the same renormalization-group flow in complementary ways: the former choose where to place gates and keep one qubit per spin, while the latter removes qubits. Section~\ref{sec:rga} shows that the two can be combined. The accuracy reported for SDRG-designed circuits was lower at weaker disorder~\cite{Joch2026}, which is also where pSDRG removes fewer qubits. Finally, no circuit was run on hardware. Our noise model is idealized: depolarizing noise on the CNOT, $\sqrt X$, and $X$ gates only, no readout, idle, or coherent errors, no crosstalk, and energies without shot noise except in the training study. The comparison between full and reduced chains is internally consistent, because both use the same noise model, transpilation, and mitigation, but the size of the advantage on a real device is not established here. Noise can also flatten the optimization landscape of deep circuits~\cite{Wang2021}, an effect that our noise-free optimization does not probe.

\textit{Measurement cost.} All noisy energies above are exact expectation values; on a device each is estimated from a finite number of shots. We estimated this cost from the stored angles of the 12-qubit circuits of Table~\ref{tab:ladder} (Appendix~\ref{app:numerics}). The Hamiltonian of either chain splits into couplings, measured in the $Z$ basis, and fields, measured in the $X$ basis. We use the variances of the two parts in the noise-free state, the share of shots kept by symmetry verification at $\lambda=1$ and 3, and the linear extrapolation. A statistical error of $10^{-3}|\Ex|$ then needs a median of about $3\times10^5$ shots per chain, and up to $1.2\times10^6$ at the 90th percentile. This is four to five times the number without mitigation. An error of $10^{-4}|\Ex|$, the size of the smallest median mitigated errors in Table~\ref{tab:ladder}, needs a hundred times more. The reduced chains at $\rc=8$ need 2\% to 13\% fewer shots than the full chains in the median, and those at $\rc=4$ 11\% to 34\% fewer. This estimate is probably too low: the variances in the noisy states are likely larger, and symmetry verification of the terms measured in the $Z$ basis needs further measurement settings. The saving of pSDRG is therefore in qubits and gates rather than in shots.

\textit{Selections.} Two choices were made after seeing the data and should be kept in mind. The depth $p$ of each circuit, the number of repetitions $R$ of the SDRG-informed circuit, or the number of layers of the hardware-efficient circuit, is the one with the smallest median mitigated error, chosen separately for each circuit and for the full and the reduced chain, and the paired statistics of Table~\ref{tab:noise} exclude the chains that pSDRG leaves unchanged. Table~\ref{tab:ladder} and \figref{fig:resources}(c,d) show all chains and all depths. For the HVA we tested in three ways whether the choice of depth favors pSDRG (Appendix~\ref{app:numerics}). With the same depth for the full and the reduced chain, the median per-chain ratio full/pSDRG at $\rc=8$ is above 1 at every depth that was run, in all 24 combinations of model, $D$, noise strength, and depth, and its 95\% interval lies above 1 in 21 of them. At $D=4$ the depths chosen on the chains of Table~\ref{tab:ladder} are also those chosen on the independent 12-qubit chains of Sec.~\ref{sec:size}, so the 12-qubit rows of Table~\ref{tab:size} test the comparison on chains that played no part in the choice. Finally, when the depth is chosen on one half of the chains and the ratio is evaluated on the other half, the held-out ratio at $\rc=8$ equals that of Table~\ref{tab:noise} or exceeds it by up to 16\%.

\textit{Observables.} For the Ising chain the reduced chain does more than reproduce the energy: local observables obtained as derivatives of the pSDRG energy and two-point functions obtained by mapping operators through the decimations reproduce site averages and disorder averages to about $10^{-3}$ at $\rc=8$. Individual sites next to a decimated strong term are less accurate, and for quantities dominated by such sites the first-order operator mapping would have to be extended to second order. Whether the same accuracy holds for the AT chain was not tested.

\textit{Relation to other qubit reductions.} Divide-and-conquer methods such as the deep VQE~\cite{Fujii2022} and block renormalization~\cite{Mehrabankar2024} reduce the number of qubits with fixed blocks, independent of the couplings. In contrast, pSDRG removes those terms whose perturbative treatment is accurate in the given realization. Parity tapering~\cite{Bravyi2017}, which we also use, removes one qubit per symmetry and is compatible with pSDRG because the decimations preserve the parities.

\textit{Classical tractability.} All test problems in this work can be solved classically: the Ising chain by free fermions, and the $\epsilon=1$ AT chain by DMRG~\cite{White1992,Schollwock2011} and, since its Hamiltonian is stoquastic, by sign-problem-free quantum Monte Carlo~\cite{Troyer2005,Bravyi2008}. We chose them because they allow the error budget to be certified chain by chain. The pSDRG step itself needs only the decimation rules of the model, which exist for random Heisenberg chains~\cite{Ma1979,Dasgupta1980,Fisher1994}, the general random AT chain~\cite{Carlon2001,Hrahsheh2014}, and two-dimensional random magnets~\cite{Igloi2018}; its accuracy in those cases remains to be tested. We make no claim of quantum advantage~\cite{Kim2023,Tindall2024,Fauseweh2024}, and shallow one-dimensional circuits such as ours are within reach of tensor-network simulation. Circuits that provably avoid barren plateaus are, moreover, often classically simulable~\cite{Cerezo2025}.

\section{Conclusions}
\label{sec:conclusions}

We have used the strong-disorder renormalization group as a tunable reduction of the problem that is handed to a variational quantum eigensolver. One parameter, the control ratio $\rc$, sets the trade-off between the qubits removed and the error introduced. For the two critical random chains studied here, the error of this classical stage behaves in a controlled way (Table~\ref{tab:key}). For a single decimation it falls as $r^{-3}$ relative to the decimated coupling. For the Ising chain it converges with chain length up to 2048 sites, and for the $\epsilon=1$ Ashkin--Teller chain its 90th percentile decreases up to 256 qubits, while the fraction of qubits removed is nearly independent of length. At the strongest disorder studied, $\rc=8$ removes 27\% of the Ising qubits and 40\% of the Ashkin--Teller qubits at a 90th-percentile energy error of order $10^{-4}$, about two orders of magnitude below that of full SDRG. In both chains the remaining error can be predicted chain by chain from the leading neglected terms; in the Ashkin--Teller chain these terms differ in sign and have to be resummed. Adding the prediction to the energy lowers the 90th-percentile error by a further factor of 4.6 to 17 and raises the fraction of qubits that can be removed at an error of $10^{-4}$ from about 30\% to about 50\%. The number of qubits saved at fixed accuracy grows in proportion to the system size over the range studied. For the Ising chain the reduced chain also reproduces site-averaged local observables and disorder-averaged correlation functions to about $10^{-3}$ at $\rc=8$.

For the variational stage with a multi-angle Hamiltonian variational ansatz, 12-qubit density-matrix simulations with depolarizing noise show that, at the strongest disorder, the reduced chains need one half to two thirds of the CNOT gates of the full chains at equal depth. After symmetry verification and zero-noise extrapolation their median error is equal to that of the full chains (Ashkin--Teller, $\pt=10^{-3}$) or 2 to 4 times smaller (the other cases), and their 90th-percentile error is 2 to 7 times smaller. Without error mitigation the full-chain circuits are no more accurate than full SDRG alone. For Ising chains of 8 to 14 qubits the advantage of the reduced chains grows with size, and with finite-shot optimization they end at a median error 2 to 2.8 times smaller. These gains shrink at weaker disorder, where pSDRG removes fewer qubits, and the control ratios show in advance how many it will remove.

The size of these gains depends on the circuit. The smaller 90th-percentile error of the reduced chains is already present without noise and reflects the limited accuracy of the variational ansatz on the full chain. For the Ising chain, a circuit designed from the SDRG clusters is more accurate than this ansatz on the full chain. With that circuit pSDRG still removes 29\% of the qubits and more than a third of the CNOT gates at the strongest disorder, but its gain in accuracy is small at 12 qubits and absent at weaker disorder. This gain grows with size as well, to a median error ratio of 1.7 at 14 qubits at the lower noise strength. The two uses of the SDRG can be combined, and their combination has the smallest 90th-percentile error at the strongest disorder. A hardware-efficient circuit with a matched number of CNOT gates is as accurate as the variational ansatz without noise, in states that break the parity symmetry. After mitigation it is less accurate in 81 of 96 cases at equal CNOT count and more accurate only in the shallowest Ising circuits; with each circuit at its best depth it is less accurate in 30 of 32 cases. For this circuit, too, pSDRG lowers the error.

The next step is a hardware run on the same 12-qubit chains, for which the density-matrix results of this work provide a direct prediction, with the angles optimized in simulation. Further steps are SDRG-designed circuits for the Ashkin--Teller chain and for larger chains, a decimation criterion based on the predicted error of each step in place of the control ratio alone, and tests on the general random Ashkin--Teller chain and on two-dimensional random transverse-field Ising models, for which SDRG rules exist and classical references are harder to obtain.

\begin{acknowledgments}
The computation for this work was performed on the high-performance computing infrastructure provided by Research Support Solutions at Missouri University of Science and Technology~\cite{Gao2024Mill}. This research received no external funding.

During the preparation of this work, the authors used the AI assistant Claude (Anthropic; models Claude Opus~5.5 and Claude Fable~5.2) to develop Python analysis codes, prepare figures in accordance with \textit{Physical Review Research} standards, and rephrase the manuscript text. The authors directed the work, reviewed and verified the codes, validated the simulations results, and critically reviewed all results and the manuscript. The author takes full responsibility for the content of this paper.
\end{acknowledgments}

\section*{Data availability}
The data that support the findings of this article are not publicly available. The data, the random seeds of all disorder realizations, and the code are available from the author upon reasonable request.

\appendix

\section{Consistency check of the Ashkin--Teller decimation rules}
\label{app:psi}

\begin{figure*}[t]
\includegraphics[width=\textwidth]{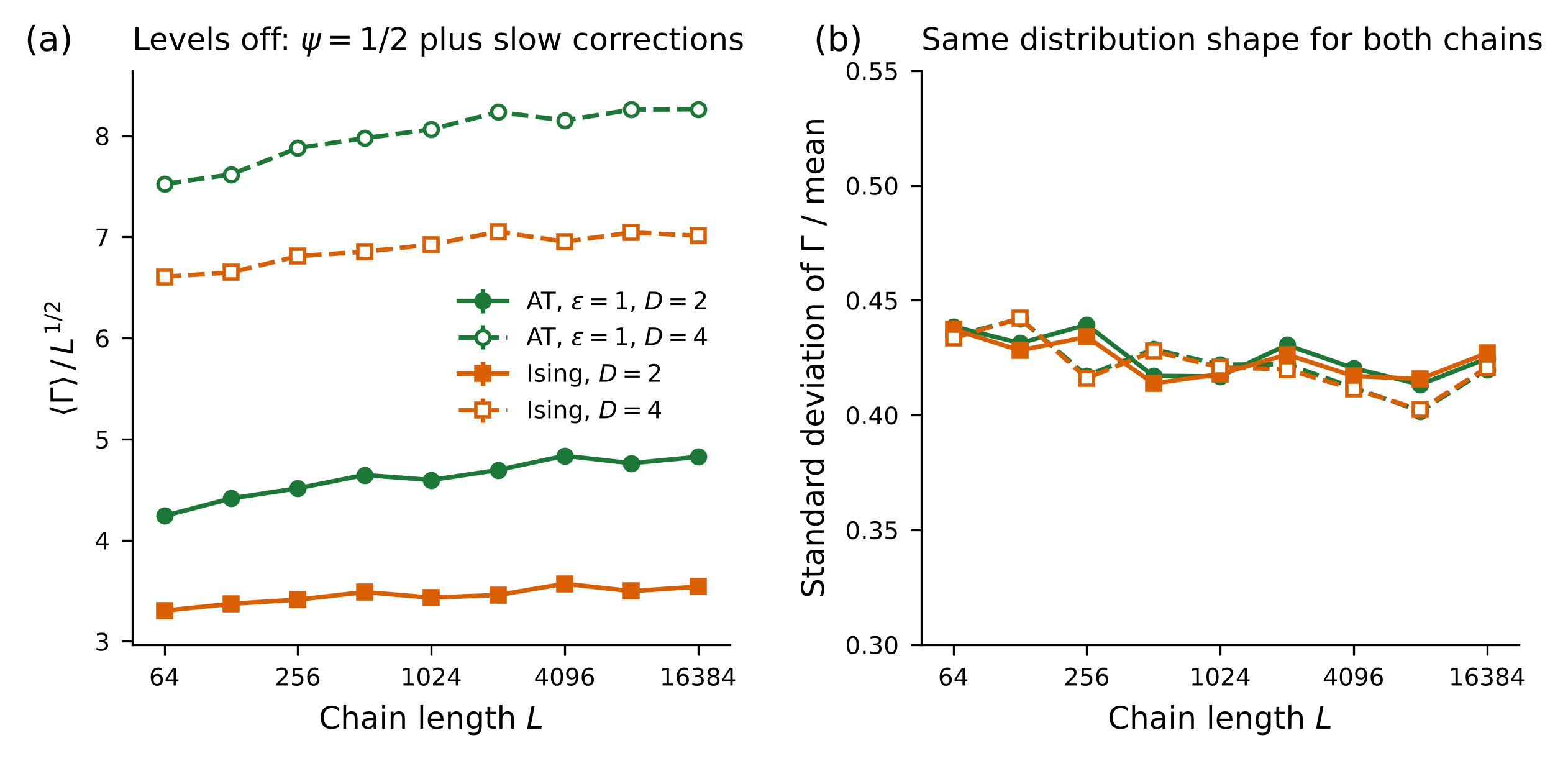}
\caption{Full SDRG on the $\epsilon=1$ AT chain and on the Ising chain with the same couplings, 2000 chains per point. (a) $\langle\Gamma\rangle/L^{1/2}$ with $\Gamma=\ln(\Omega_0/\Omega_{\mathrm{last}})$; the slow upward drift is a correction to scaling, and fits of $aL^{\psi}+b$ give $\psi=0.50(1)$ for both models. (b) Ratio of the standard deviation of $\Gamma$ to its mean.}
\label{fig:psi}
\end{figure*}

As a check that Eqs.~\eqref{eq:ATsite} and \eqref{eq:ATbond} reproduce the known physics, we ran full SDRG on both models with the same couplings ($L=64$ to $16\,384$ sites or rungs, $D=2$ and 4, 2000 chains per point). Let $\Omega_0$ be the largest coupling of the original chain and $\Omega_{\mathrm{last}}$ the coupling removed in the last decimation. The logarithmic energy scale $\Gamma=\ln(\Omega_0/\Omega_{\mathrm{last}})$ should grow as $L^{\psi}$ with the tunneling exponent $\psi=1/2$ at the infinite-randomness fixed point~\cite{Fisher1995}. Fits of $\langle\Gamma\rangle=aL^{\psi}+b$ for $L\ge64$ give $\psi=0.504(9)$ and $0.500(9)$ for the AT chain at $D=2$ and 4, and $0.503(9)$ and $0.497(9)$ for the Ising chain (\figref{fig:psi}); the uncertainties are bootstrap standard errors from 2000 resamples of the chains at each size. The ratio of the standard deviation of $\Gamma$ to its mean is 0.40 to 0.44 at all $L$ for both models, the fraction of site decimations tends to 0.500, and the AT value of $\langle\Gamma\rangle$ exceeds the Ising one by a factor of 1.36 ($D=2$) or 1.18 ($D=4$) at $L=16\,384$. As expected~\cite{Senthil1996}, the factor of 2 in the AT rules changes nonuniversal scales but not the exponent.

\section{Third-order error of a decimation}
\label{app:third}

This appendix derives Eqs.~\eqref{eq:third} and \eqref{eq:thirdAT} and states the approximation behind Eqs.~\eqref{eq:resum} and \eqref{eq:estAT}.

\textit{General expression.} We write the Hamiltonian as $H=H_0+V+H_{\mathrm{rest}}$. Here $H_0$ is the decimated term, $P$ projects onto its ground level, and all its excited states lie at the gap $\Delta$ above that level; $V$ contains the couplings of the decimated term to its neighbors and obeys $PVP=0$; $H_{\mathrm{rest}}$ contains all other terms and commutes with $H_0$. With $Q=1-P$, degenerate perturbation theory gives the effective Hamiltonian in the ground level of $H_0$,
\begin{align}
H_{\mathrm{eff}}&=PH_0P+H_{\mathrm{rest}}-\frac{PVQVP}{\Delta}+H^{(3)},\\
H^{(3)}&=\frac{PVQVQVP}{\Delta^2}+\frac{P\,[V,[H_{\mathrm{rest}},V]]\,P}{2\Delta^2},
\label{eq:H3}
\end{align}
up to terms of fourth order in $V$ and $H_{\mathrm{rest}}$. The first three terms of $H_{\mathrm{eff}}$ are the SDRG rules of Sec.~\ref{sec:models}: the energy shift and the generated coupling. The leading error of the decimation is therefore $\Ex-E_{\mathrm{SDRG}}\simeq\langle H^{(3)}\rangle$, taken in the ground state of the chain that remains. The double commutator in Eq.~\eqref{eq:H3} results from expanding the energy denominator $\Delta+\omega$ of the second-order term to first order in the energy $\omega$ that $V$ costs in the rest of the chain.

\textit{Ising chain.} For the decimation of site $i$, $\Delta=2h_i$ and $V=-Z_iA$. The excited level is a single state, so $QVQ=0$ and the first term of Eq.~\eqref{eq:H3} vanishes. Since $Z_i^2=1$, the second term is $[A,[H_{\mathrm{rest}},A]]/(8h_i^2)$. Only the fields of the two neighbors fail to commute with $A$. For a neighbor $n$, $[Z_n,[-h_nX_n,Z_n]]=4h_nX_n$, and the cross terms between the two neighbors vanish, which gives Eq.~\eqref{eq:third}.

\textit{Ashkin--Teller chain.} On every rung let $u^1=Z_1$, $u^2=Z_2$, and $u^3=Z_1Z_2$, so that $b_i=\sum_au_i^au_{i+1}^a$, $(u^a)^2=1$, and $u^1u^2u^3=1$. For the decimation of rung $i$, $\Delta=4h_i$, the three excited states are $|a\rangle=u_i^a|0\rangle$, and
\begin{equation}
V=-\sum_{a=1}^{3}u_i^aB_a,\qquad B_a=J_{i-1}u_{i-1}^a+J_iu_{i+1}^a .
\end{equation}
In the double commutator, $Pu_i^au_i^bP=\delta_{ab}P$ leaves $\sum_a[B_a,[H_{\mathrm{rest}},B_a]]$. With $[u,[H,u]]=2(uHu-H)$ for $u^2=1$, and with $\sum_au_n^ag_nu_n^a=-g_n$, because every $u^a$ reverses two of the three terms of $g_n$, each neighbor contributes $\sum_a[u_n^a,[-h_ng_n,u_n^a]]=8h_ng_n$. Division by $2\Delta^2=32h_i^2$ gives the first term of Eq.~\eqref{eq:thirdAT}. In the first term of Eq.~\eqref{eq:H3} the matrix element $\langle0|u_i^aQu_i^bQu_i^c|0\rangle$ equals 1 if $a$, $b$, and $c$ are all different and vanishes otherwise. The six orderings contribute equally, because the $B_a$ commute, so that
\begin{align}
PVQVQVP&=-6\,B_1B_2B_3\,P,\\
B_1B_2B_3&=J_{i-1}^3+J_i^3+J_{i-1}J_i\,(J_{i-1}+J_i)\,\tilde b ,
\end{align}
with $\tilde b=\sum_au_{i-1}^au_{i+1}^a$. Division by $\Delta^2=16h_i^2$ gives the second and third terms of Eq.~\eqref{eq:thirdAT}. The Ising chain has no such contribution, because its excited level consists of one state. As a direct check, for one rung between two neighbors with fixed configurations and $h_i=1$, $J_{i-1}=0.01$, $J_i=0.02$, the exact energy minus the second-order result is $-1.0160\times10^{-5}$ for $\tilde b=3$ and $-1.118\times10^{-6}$ for $\tilde b=-1$; the last two terms of Eq.~\eqref{eq:thirdAT} give $-1.0125\times10^{-5}$ and $-1.125\times10^{-6}$. For the decimation of bond $i$ the same steps apply with fields and couplings exchanged: $H_0=-J_ib_i$ has a fourfold ground level, in which the two rungs are aligned, and the gap $4J_i$; $V=-h_ig_i-h_{i+1}g_{i+1}$; and the three terms of $g$ take the role of the $u^a$.

\textit{Resummation.} The expansion of $1/(\Delta+\omega)$ to first order fails when $\omega$ is comparable to $\Delta$. In Eqs.~\eqref{eq:resum} and \eqref{eq:estAT} we keep $\omega$ in the denominators and replace it by its mean value. For the Ising chain an intermediate state costs $\omega=2h_nX_n$ on neighbor $n$, with mean $2e_n$, which turns the second-order energy $-J_n^2/(2h_i)$ into $-J_n^2/[2(h_i+e_n)]$ and gives Eq.~\eqref{eq:resum}. For the AT chain an intermediate state in which one $u^a$ has acted on neighbor $n$ costs $2h_n$ times the two terms of $g_n$ that $u^a$ reverses. The three terms of $g_n$ have equal expectation values at $\epsilon=1$, so the mean cost is $4e_n$ with $e_n=h_n\langle g_n\rangle/3$. Two different $u^a$ on the same neighbor multiply to the third one and cost $4e_n$ again, and steps on both neighbors cost $4(e_l+e_r)$. Replacing every denominator $\Delta$ by $\Delta$ plus the mean cost of the intermediate state gives $t_1$ and $t_2$ of Eq.~\eqref{eq:estAT}, and, for the three orders in which two steps on one neighbor and one step on the other can occur, the weights $w_l$ and $w_r$ of $t_3$. This replacement of an operator in a denominator by its mean is an approximation. We justify it by the tests of Sec.~\ref{sec:estimate}.

\section{Numerical details}
\label{app:numerics}

\textit{Disorder realizations.} Each chain is generated from a seeded random-number stream that depends on the chain length, the disorder strength, the sample index, and a tag for each data set, so that the full and reduced chains, all values of $\rc$, the full-SDRG baseline, and the observables refer to the same realizations. Independent tags were used for the pilot runs, the error-budget runs, the 12-qubit noise study, the size study, and the training study. All realizations that were generated are included in the statistics. The Ising data set also contains $D=0.5$, where pSDRG removes fewer than 5\% of the sites at $\rc=2$ and fewer than 0.3\% for $\rc\ge4$; it is not shown.

\textit{Exact diagonalization.} Single-decimation errors (Sec.~\ref{sec:budget}) were computed by dense exact diagonalization of 8-qubit chains for both models. AT chains of up to 10 rungs, full or reduced, were diagonalized in the tapered sector $P_1=P_2=+1$, in which the bond operators $b_i$ are diagonal in a basis of bond variables and the rung operators $g_i$ are diagonal after a Walsh--Hadamard transform; this was checked against the untapered Hamiltonian.

\textit{DMRG.} AT reference energies for more than 10 rungs were obtained with the two-site DMRG of TeNPy~\cite{Hauschild2018} (version 1.1.1), with each rung treated as one four-dimensional site, a product state as the initial state, and the maximal bond dimension raised in stages to $\chi=128$ ($D=1$) or $\chi=64$ ($D=2$ and 4). For one chain in ten the energy of the full chain was recomputed with $\chi=192$ or 128; the largest relative change was $8.1\times10^{-7}$. For one reduced chain (128 rungs, $D=4$, $\rc=32$) the dense diagonalization of a $256\times256$ effective Hamiltonian inside a DMRG sweep did not converge in LAPACK (\texttt{numpy.linalg.eigh}); for this chain the calculation was repeated with a fallback to another LAPACK driver (\texttt{scipy.linalg.eigh}) for that matrix, and the repeated run reproduced the other four energies of the chain to all digits. Errors below about $10^{-6}$, which occur only at $D=1$ and $\rc\ge16$, are therefore not resolved.

\textit{Free fermions.} For the Ising chain the ground-state energy was computed as minus the sum of the positive eigenvalues of the $2L\times2L$ tridiagonal matrix with zero diagonal and off-diagonal elements $h_1,J_1,h_2,\dots,J_{L-1},h_L$, which are the singular values of the matrix $B$ of Sec.~\ref{sec:observables}. At strong disorder the smallest singular values of $B$ are far below $10^{-16}\|B\|$. A dense singular value decomposition, or the eigenvectors of the tridiagonal matrix, then mixes nearly degenerate modes; this leaves the energy intact but gives wrong long-range correlations. For the observables we therefore computed the singular value decomposition with LAPACK \texttt{dbdsqr}~\cite{Demmel1990} and verified it against an 80-digit singular value decomposition for a chain with a smallest singular value of $6\times10^{-25}$. Exact correlations were checked against exact diagonalization to $3\times10^{-11}$, and the pSDRG energy obtained in the observable code agrees with the energy-only implementation to $10^{-15}$.

\textit{Full SDRG.} The full-SDRG baseline uses the rules of Sec.~\ref{sec:models} for every term in order of decreasing coupling, on the same chains as the pSDRG data, and was checked against the pSDRG code with $\rc=0$.

\textit{Error estimate.} Equation~\eqref{eq:est} was evaluated by recording every decimation and differentiating the remaining energy in reverse mode through this record; the recorded pSDRG energy agrees with the production code to $2\times10^{-15}$. The test used 1000 chains for $L=32$ and 64, 500 for $L=128$ and 256, and 200 for $L=512$, for $D=1$, 2, and 4 and $\rc=2$ to 32, with the couplings of the error-budget data set. Percentiles of the corrected error refer to $|\Ex-E_{\mathrm{corr}}|/|\Ex|$ over all chains. For the AT chain, Eq.~\eqref{eq:estAT} was evaluated in the same way on the chains and reference energies of the error-budget data set (8 to 128 rungs, 200 chains for each size and $D$, $\rc=4$ to 32); the recorded energy shifts agree with the stored ones to $3\times10^{-14}$ and the numbers of rungs kept are identical in all cases. Statistics of the predicted error use the chains with at least one decimation. The resummation of Eq.~\eqref{eq:estAT} was fixed before it was evaluated and was not adjusted to any data set; the 200 chains of 6 rungs, generated with an independent seed, are therefore an independent test of it. The single-decimation check of Eq.~\eqref{eq:thirdAT} used chains of five rungs with couplings uniform on $(0.5,1)$ and the expectation values of the exactly diagonalized chain after the decimation. The 12-qubit test used the 200 chains for each $D$ of the noise study.

\textit{Variational and noisy simulations.} Multi-angle HVA circuits were optimized as state vectors in the tapered sector with exact adjoint gradients, using L-BFGS-B with at most 600 iterations and a gradient tolerance of $10^{-10}$ from three starting points per depth. Circuits were transpiled with Qiskit~\cite{JavadiAbhari2024} (version 2.6.3) at optimization level 3 with a linear coupling map and a fixed transpiler seed, and simulated as exact density matrices with Qiskit Aer (version 0.17.2). CNOT folding was applied after transpilation, so that the folded circuits have the same layout as the unfolded ones. For chains that pSDRG decimates completely no circuit is run, and the classical energy $E_{\mathrm{shift}}$ is used. All bootstrap intervals are 95\% percentile intervals, of the median unless stated otherwise, obtained from 2000 resamples of the chains with replacement. Finite-shot energies were obtained by sampling bitstrings from the exact state in the $Z$ basis and, after a Walsh--Hadamard transform, in the $X$ basis. Parameter-shift gradients, $\partial E/\partial\theta=E(\theta+\pi/4)-E(\theta-\pi/4)$ for our gate convention, were checked against adjoint gradients to $3\times10^{-15}$; each Adam step (learning rate 0.05) costs $2N_\theta$ energy evaluations, which gives 43 steps for the full chain and 59 on average for the reduced chain at the shot budget of 3000 SPSA iterations. The total shot budgets were $1.2\times10^{7}$, $4.9\times10^{7}$, and $2.0\times10^{8}$ shots for 1024, 4096, and 16\,384 shots per basis. SPSA used 3000 iterations with a first step of 0.15 or 0.05.

\textit{Test of the depth selection.} For the HVA on the 12-qubit chains we repeated the paired comparison of Table~\ref{tab:noise} in three ways. (i) Fixed depth: the same $p$ for the full and the reduced chain, $p=1$ to 4 for the Ising chain and $p=1$ and 2 for the AT chain, at $D=2$ and 4 and both noise strengths. At $\rc=8$ the median ratio full/pSDRG lies between 1.02 and 6.6 in all 24 cases; its 95\% interval lies above 1 in 21 and includes 1 in the other three (AT chain at $\pt=10^{-3}$ and $p=2$ for $D=2$ and 4, and at $\pt=3\times10^{-3}$ and $p=1$ for $D=2$); and the 90th-percentile error of the reduced chains is the smaller one in all 24. At $\rc=4$ the ratio is above 1 in 22 of the 24 cases, and its interval lies below 1 only for the AT chain at $D=4$, $\pt=10^{-3}$, and $p=2$, the case of Table~\ref{tab:noise}. (ii) Independent chains: the 100 chains of 12 qubits of the size study (Sec.~\ref{sec:size}) come from a separate random-number stream, and the depths that minimize the median error on them are the ones chosen on the 200 chains of Table~\ref{tab:ladder}, for both models, both noise strengths, and every target of the size study. (iii) Split halves: in 1000 random splits of the 200 chains, the depths were chosen on one half and the paired ratio was evaluated on the other. The median over splits of the held-out ratio differs from the ratio of Table~\ref{tab:noise} by 0 to $+16\%$ at $\rc=8$ and by $-7\%$ to $+6\%$ at $\rc=4$. At $\rc=8$ it is above 1 in at least 95\% of the splits in seven of the eight cases, and in 62\% for the AT chain at $D=4$ and $\pt=10^{-3}$, where Table~\ref{tab:noise} shows no resolved difference.

\textit{Bootstrap of the classical stage.} For the 90th percentiles of Sec.~\ref{sec:budget}, Tables~\ref{tab:sizeclass} to \ref{tab:est}, and \figref{fig:budget}, each resample draws chains with replacement and keeps all values of $\rc$ of a drawn chain, so that the interpolation of Table~\ref{tab:saved} and the gain of Table~\ref{tab:est} are recomputed on the same resampled chains. Chains of different sizes are independent and are resampled independently; the interval of a ratio between two sizes is taken from the ratio of the resampled values. The interpolated fraction is computed only in resamples in which the target lies within the range of $\rc$.

\textit{Further tests.} The error relative to the remaining chain and the lowest excitation energy (Secs.~\ref{sec:sizeerr} and \ref{sec:observables}) use the chains of the Ising error budget (512 sites, 200 chains; 2048 sites, the first 50 chains), whose exact and pSDRG energies agree with the production data to $2\times10^{-12}$, and the AT chains of 128 rungs. The smallest singular value is computed with \texttt{dbdsqr} without singular vectors, which keeps its high relative accuracy for values far below machine precision~\cite{Demmel1990}.

The comparison at matched cost (Sec.~\ref{sec:hea}) pools all configurations that were run on all 200 chains at $D=4$: the HVA at every depth, the SDRG-informed circuit at every number of repetitions, and both variants of the hardware-efficient circuit at every length; the cost of a configuration is the median number of CNOT gates over the chains, and the chains that pSDRG solves completely count with zero gates. The deeper noise-free HVA on the full AT chains uses the optimizer of the production runs (layer by layer with warm starts, three starts per depth) up to $p=6$; at $p=1$ and 2 it reproduces the stored energies in the median to $10^{-12}$, and the medians and 90th percentiles agree with Table~\ref{tab:ladder} within 4\%. Its CNOT counts at $p\ge3$ are estimated from circuits transpiled with generic angles, which have 16 more CNOT gates than the optimized circuits at $p=1$ and 2; we subtract this offset.

For the measurement cost (Sec.~\ref{sec:discussion}) we rebuilt the noise-free state of each circuit from its stored angles (its energy agrees with the stored one to $4\times10^{-14}$) and computed the variances $v_Z$ and $v_X$ of the two parts of the Hamiltonian. With an optimal split of $N$ shots between the two bases, an unmitigated estimate has the variance $(\sqrt{v_Z}+\sqrt{v_X})^2/N$. Symmetry verification keeps the fraction $w_\lambda$ of the shots, the parity weight of the noisy run at folding factor $\lambda$. For $(3E_1-E_3)/2$ with an optimal split between $\lambda=1$ and 3, the number of shots for a standard error $\varepsilon|\Ex|$ is $(\sqrt{v_Z}+\sqrt{v_X})^2\,(1.5\,w_1^{-1/2}+0.5\,w_3^{-1/2})^2/(\varepsilon\Ex)^2$. Chains that pSDRG solves completely need no shots.

\textit{SDRG-informed circuit.} The circuits of Sec.~\ref{sec:rga} were optimized without noise as state vectors with exact adjoint gradients, using L-BFGS-B with at most 600 iterations and a gradient tolerance of $10^{-10}$ from three starting points for each $R$. The starting angles were drawn from a normal distribution of width 0.1, as in Ref.~\cite{JochFauseweh2026}; for $R=2$ one starting point was the optimum at $R=1$ extended by small random angles. The matching rule selects a bond when a field and an adjacent coupling, or two adjacent couplings, have a relative difference $|a-b|/\max(a,b)$ below a tolerance $t$; we used $t=0.99$ and no lower cutoff on the couplings, which selects on average 10.2 ($D=4$) and 10.8 ($D=2$) of the 11 bonds of the full chains. The state-vector simulator written for these circuits was checked against the free-fermion energy, against Qiskit, and against finite-difference gradients. Transpilation, noise model, CNOT folding, and mitigation are identical to those of the HVA circuits. The size study with this circuit used the chains of the HVA size study, with $R=1$ and 2 and the same settings.

\textit{Hardware-efficient circuit.} The circuits of Sec.~\ref{sec:hea} act on the untapered qubits, 12 for both models, with the two qubits of an AT rung adjacent on the line. The number of layers is the CNOT count of the transpiled HVA circuit of the same chain, target, and depth, computed from its optimized angles, divided by $n-1$ and rounded, and at least 1. The comparison at equal CNOT count pairs, on each chain, the hardware-efficient circuit with the HVA circuit of the same target and noise strength at the depth $p$ to which its layers were matched. The angles were optimized as for the SDRG-informed circuit, with at most 1000 iterations from six starting points: one near the state $|{+}\rangle^{\otimes n}$ with all later angles zero, and the others alternately with small normal angles and with angles uniform in $(-\pi,\pi)$. The penalty term enters only the optimization; all reported energies are expectation values of $H$. The parity weights quoted in Sec.~\ref{sec:hea} are those of the noisy circuits at $\pt=10^{-3}$.

\textit{Workflow.} The error-budget, noise, and size studies and the SDRG-informed and hardware-efficient circuits were run as job arrays on the Mill cluster, with resumable output files and automatic resubmission of jobs that reached the 23-hour wall-time limit; the observable and training studies and the full-SDRG baseline were run on a workstation. The software environment was Python 3.11 with NumPy 2.2.6 and SciPy 1.15.3.

\bibliography{refs}

\end{document}